\documentclass[a4paper,11pt]{article}

\usepackage{jheppub}
\usepackage[english]{babel}
\usepackage[dvipsnames]{xcolor}
\usepackage[T1]{fontenc}
\usepackage{cite}
\usepackage{relsize,scalerel}
\usepackage[export]{adjustbox}
\usepackage{amsmath, amsfonts, amssymb}
\usepackage{slashed}
\usepackage{longtable}
\usepackage{booktabs}
\usepackage[normalem]{ulem}
\usepackage{simpler-wick}

\allowdisplaybreaks

\graphicspath{{./figures/}}
\makeatletter
\g@addto@macro\bfseries{\boldmath}
\makeatother

\usepackage{mciteplus}

\newcommand{\dg}[1]{\includegraphics[scale=0.76,valign=c]{figs/diag#1.pdf}}

\newcommand{\bbone}{\text{\usefont{U}{bbold}{m}{n}1}}
\MakeRobust{\bbone}

\newcommand{\mE}{m_{\text{E}}}
\newcommand{\muB}{\mu_\text{B}}

\newcommand{\pt}{{\vec{p}}}

\renewcommand{\vec}{\mathbf}

\renewcommand{\epsilon}{\varepsilon}

\newcommand{\as}{\alpha_s}

\newcommand{\cint}{\mathop{}\mathopen{\rlap{\kern0.10em\raisebox{0.05ex}{$C$}}}\int}

\author[a]{Aapeli Kärkkäinen,}
\emailAdd{aapeli.karkkainen@helsinki.fi}

\author[a]{Pablo Navarrete,}
\emailAdd{pablo.navarrete@helsinki.fi}

\author[a]{Mika Nurmela,}
\emailAdd{mika.nurmela@helsinki.fi}

\author[b,a]{Risto Paatelainen,}
\emailAdd{risto.paatelainen@helsinki.fi}

\author[c]{York Schröder,}
\emailAdd{yschroder@ubiobio.cl}

\author[d]{Kaapo Seppänen}
\emailAdd{kaapo.seppaenen@unibe.ch}

\affiliation[a]{Department of Physics and Helsinki Institute of Physics, P.O.~Box 64, FI-00014 University of Helsinki, Finland}
\affiliation[b]{Department of Physics and Astronomy, FI-20014 University of Turku, Finland}
\affiliation[c]{Centro de Ciencias Exactas, Departamento de Ciencias Básicas, Universidad del Bío-Bío, Avenida
Andrés Bello 720, Chillán, Chile}
\affiliation[d]{Institute for Theoretical Physics, University of Bern, Sidlerstrasse 5, 3012 Bern, Switzerland}

\abstract{
We evaluate all four-loop vacuum diagrams contributing to the pressure of a
general $\mathrm{SU}(N_c)$ gauge theory with an arbitrary number of massless
fermion flavors $N_f$ at zero temperature and equal nonzero chemical
potentials. The calculation is performed using a combination of analytic and
numerical techniques tailored to multi-loop finite-density perturbation theory.
In particular, we employ a finite-density formulation of Loop-Tree Duality to
numerically evaluate the most challenging infrared-finite and
infrared-divergent four-loop master integrals. Our results supply the last missing contribution to the pressure of cold and dense unpaired
quark matter at next-to-next-to-next-to-leading order in the strong coupling constant. This completes the first new order in the weak-coupling expansion of the pressure since the three-loop calculation of Freedman and McLerran in 1977, thereby advancing the first-principles description of Quantum Chromodynamics into a regime where conventional lattice methods are hindered by the sign problem.}

\title{The full four-loop contribution to the pressure of cold and dense QCD}

\preprint{HIP-2026-28/TH}

\begin{document}
\maketitle

\section{Introduction}

A quantitative first-principles description of the thermodynamics of Quantum Chromodynamics (QCD) at high baryon density remains an outstanding challenge of strong-interaction physics~\cite{Brambilla:2014jmp,Gross:2022hyw}. While lattice gauge theory provides a fully nonperturbative approach to QCD at
high temperature and vanishing or small baryon density~\cite{Aoki:2006we,HotQCD:2018pds,Borsanyi:2020fev, Abuali:2025tbd}, the
fermion sign problem prevents an analogous treatment at low temperature and large baryon chemical
potential $\muB$~\cite{Nagata:2021ugx,Aarts:2026uiu}.
Nevertheless, owing to asymptotic freedom, the thermodynamics of QCD at asymptotically high  $\muB$ can be computed systematically through a weak-coupling expansion in the strong coupling constant $\alpha_s$.
Extending this expansion to higher perturbative orders is essential both for establishing the quantitative domain of applicability of perturbative QCD and for providing the asymptotic high-density QCD constraint that underpins model-agnostic inference of the neutron-star equation of state~\cite{Kurkela:2014vha,Annala:2017llu,Annala:2021gom,Annala:2023cwx,Komoltsev:2023zor,Gorda:2023usm,Gorda:2022jvk,Komoltsev:2021jzg}.

Despite nearly five decades of effort, no complete perturbative calculation of
the QCD pressure at high $\muB$ has been achieved beyond the seminal three-loop
result of Freedman and McLerran~\cite{Freedman:1976ub}, corresponding to
next-to-next-to-leading order (N2LO) in $\alpha_s$. This long-standing gap
has two origins. First, the dense medium changes the structure of the weak-coupling expansion
itself: starting at three loops, the naive loop expansion suffers from
infrared divergences, which are cured only by resumming the dynamical
screening of long-wavelength gluons. As a result, the pressure is not a pure power series in $\alpha_s$ but also
contains logarithms of the coupling, and contributions from different momentum
scales must be computed separately and then combined.
Second, finite-density multi-loop calculations pose formidable technical
challenges, with a complexity that increases dramatically at each perturbative
order. In particular, the multi-loop techniques that are standard in vacuum,
such as integration-by-parts (IBP)
reduction~\cite{Chetyrkin:1981qh,Laporta:2000dsw} and differential
equations~\cite{Kotikov:1990kg,Remiddi:1997ny,Henn:2013pwa}, are far less
developed at finite density, where the chemical potential, entering through
the quark propagators, alters their analytic structure and leaves the loop
integrals invariant only under spatial rotations.

Over the past several years, substantial progress has been made toward closing
this gap by extending the pressure to next-to-next-to-next-to-leading order
(N3LO), i.e.\ to $O(\alpha_s^3)$. In a series of
works~\cite{Gorda:2018gpy,Gorda:2021znl,Gorda:2021kme,Fernandez:2021jfr}, the
\emph{soft} contribution at this order was determined using the
Hard-Thermal-Loop (HTL) effective
theory~\cite{Braaten:1989mz,Braaten:1991gm}. It arises from gluons with
momenta of the order of the screening scale $\mE \sim \sqrt{\alpha_s}\mu$,
where $\mu$ is the quark chemical potential. The \emph{mixed}
contribution, which involves both the soft scale and the hard scale $\mu$, was
subsequently obtained in~\cite{Gorda:2023mkk}. Together, these results fix the
coefficients of the logarithmically enhanced terms of order
$\alpha_s^3\ln^2\alpha_s$ and $\alpha_s^3\ln\alpha_s$, which arise from the
ratio of the two scales $\mE^2/\mu^2 \sim \as$. The only missing piece of the full N3LO pressure
is therefore the non-logarithmic term of order $\alpha_s^3$, which requires
the \emph{hard} contribution, associated with the scale $\mu$ alone and given
by the complete set of connected four-loop vacuum diagrams of QCD at finite
density.

The structure of the hard contribution was established in~\cite{Karkkainen:2025nkz}. That work identified
all four-loop vacuum diagrams contributing at $O(\alpha_s^3)$ and developed a
finite-density generalization of the canonicalization procedure
of~\cite{Navarrete:2024ruu}, allowing the reduction of an initial set of about
$10^5$ distinct four-loop dense integrals in general covariant gauges to
approximately one hundred master integral structures, organized into six
gauge-invariant $\mathrm{SU}(N_c)$ color structures with $N_f$ fermion species. In
addition, infrared-sensitive contributions involving multiple quark loops were
shown to map onto the HTL effective theory, allowing their infrared divergences
to cancel analytically against the corresponding effective-theory
contributions. Two steps were left open, however: the finite parts of the
master integrals were not fully computed, and the cancellation of the remaining
ultraviolet divergences was not demonstrated explicitly.

In this work, we complete both steps. Several of the master integrals correspond to highly
nontrivial four-loop topologies whose analytical evaluation at finite density lies beyond existing
methods. We therefore combine state-of-the-art perturbative techniques, including cutting rules
\cite{Ghisoiu:2016swa} and IBP reduction adapted to finite-density systems, with the recently developed finite-density formulation of Loop-Tree Duality (LTD), known as dense LTD (dLTD) \cite{Navarrete:2024zgz}, a highly automated numerical framework inspired by recent advances in the high-performance evaluation of scattering amplitudes in collider physics \cite{Catani:2008xa,Bierenbaum:2010cy,Capatti:2019ypt,Runkel:2019yrs,Capatti:2020ytd,JesusAguilera-Verdugo:2020fsn,Aguilera-Verdugo:2020set,Capatti:2022mly}. In particular, we employ dLTD to determine the finite parts of the most challenging infrared-finite and infrared-divergent master integrals.

Using these tools, we obtain the hard contribution to the
N3LO pressure for a general $\mathrm{SU}(N_c)$ gauge theory with $N_c$
colors and an arbitrary number of massless fermion flavors $N_f$, by evaluating
all four-loop master integrals needed at this order. The main result, given in Eqs.~\eqref{eq:c0general} and~\eqref{eq:c0qcd}, determines the last unknown constant entering the
non-logarithmic $O(\alpha_s^3)$ term of the N3LO pressure, denoted $c_0$ in Ref.~\cite{Gorda:2023mkk}, for each color
structure, yielding $c_0 = -40.84(5)$ ($0.1\%$ numerical precision) for $N_c=N_f=3$. The calculation passes several stringent checks. Two independent pipelines carry out the reduction from Feynman diagrams to a common basis of 78 master integrals, yielding identical expressions for the hard contribution, with all dependence on the covariant-gauge parameter $\xi$ canceling in each implementation.
We also evaluate many of the master integrals using more than one method and find
agreement within numerical uncertainties.
Moreover, we explicitly verify the cancellation of all divergences: the ultraviolet poles are removed by gauge coupling renormalization, while the infrared poles cancel against the soft and mixed contributions.

With this result, the pressure of cold unpaired quark matter is known in full at N3LO, the first complete new order in its weak-coupling expansion since the three-loop result nearly fifty years ago. While here we focus on the calculation and validation of the four-loop hard contribution, a detailed analysis of the resulting N3LO pressure and its theoretical uncertainties is presented in a companion Letter~\cite{companion}.
Since our results are general in $N_c$ and
$N_f$, they can, in principle, be compared with low-temperature lattice simulations of two-color QCD at finite quark chemical potential~\cite{Iida:2022hyy,Iida:2024irv} and, using the known phase-quenching correction~\cite{Moore:2023glb,Navarrete:2024zgz}, with zero-temperature lattice results for QCD at finite isospin chemical potential~\cite{Abbott:2024vhj}, up to pairing contributions.

The remainder of this paper is organized as follows. Section~\ref{sec:setup} introduces the theoretical setup. In Sections~\ref{sec:reduction} and~\ref{sec:intevaluation}, we reduce the four-loop
diagrams to master integrals and evaluate them in dimensional regularization. Section~\ref{sec:renormalization} presents the renormalized
hard contribution to the pressure. In Section~\ref{sec:c0}, we determine the remaining constant
$c_0$ and give the full N3LO pressure for $N_c=N_f=3$. We conclude in Section~\ref{sec:discussion}. A number of technical details are relegated to the appendices.

\section{Setup}
\label{sec:setup}

We consider an $\mathrm{SU}(N_c)$ gauge theory with an arbitrary number $N_f$ of massless quark flavors at zero temperature. In anticipation of the phenomenologically relevant beta-equilibrated three-flavor case, we set all quark chemical potentials $\mu_f$ equal, so that $\mu_f \equiv \mu = \mu_\text{B}/3$.

The equilibrium thermodynamic pressure of cold and dense QCD can be obtained from the logarithm of the Euclidean partition function (see, e.g. \cite{Laine:2016hma} for a recent textbook),
\begin{equation}
\label{eq:pQCD}
    p(\mu) = \lim_{\beta V\to\infty} \frac{1}{\beta V} \ln\int \mathcal{D}[A_\mu,\bar{\psi},\psi]\;\exp\left[ -\int_0^\beta \text{d}\tau \int \text{d}^d\mathbf{x}\; \left(\mathcal{L}_{\text{E}}-\mu j_0 \right)  \right],
\end{equation}
where $\beta=1/T$, $V$ is the spatial volume, and $j_0$ is the quark number density.
We take both $\beta$ and $V$ to infinity. In momentum space, the chemical potentials shift the quarks' temporal momentum components by an imaginary amount, $p_0\to p_0+i\mu$, while at zero temperature free bosons are in vacuum. We treat Eq.~\eqref{eq:pQCD} in a weak-coupling expansion in the normal (unpaired) phase and write $p=p_\text{hard}+p_\text{mixed}+p_\text{soft}$, where each term encodes the contribution of the corresponding momentum scale in cold and dense QCD \cite{Gorda:2021znl}. In the present work we concentrate on $p_\text{hard}$, which is obtained from a strict loop expansion of $p(\mu)$ in Eq.~\eqref{eq:pQCD}, with both ultraviolet (UV) and infrared (IR) divergences regulated in dimensional regularization with $D=4-2\varepsilon$. Given that the sole scale of the problem is the chemical potential $\mu$, dimensional analysis dictates that $p \propto \mu^4$. Therefore, we set $\mu=1$ unless otherwise stated.

The bare (unrenormalized) pressure $p_{\text{hard}}^{\text{bare}}$ from particles with hard momenta can be expressed as an expansion in the bare gauge coupling $g$,
\begin{equation}
\label{eq:phardbare}
p_{\text{hard}}^{\text{bare}} = p_1 + g^2\, p_2 + g^4\, p_3 + g^6\, p_4 + O(g^8) ,
\end{equation}
where $p_1 = \frac{N_c N_f}{12\pi^2}$ is the pressure of a free Fermi gas of massless quarks, derived by performing the functional integration in Eq.~\eqref{eq:pQCD} for the terms bilinear in the fields. The $p_L$ terms with $L>1$ in Eq.~\eqref{eq:phardbare} are corrections stemming from interactions, and are obtained by summing up all connected one-particle-irreducible vacuum (no external legs) Feynman diagrams at a fixed loop order $L$. Each of these contributions can be further decomposed into distinct groups according to the number of quark flavors and group-theory factors,
\begin{equation}
\label{eq:pL}
    p_L = (N_c^2-1) \sum_{j=1}^{L-1} \sum_{i=0}^{L-1-j} N_f^j C_F^i C_A^{L-1-j-i} p_{Lji},
\end{equation}
where $C_A=N_c$ and $C_F=(N_c^2-1)/(2N_c)$. Each quark loop appearing in the corresponding diagram contributes a factor $N_f$, and the maximal number of quark loops in a diagram is $L-1$; the purely gluonic contributions are absent in a strictly zero-temperature plasma and therefore not considered here.\footnote{See Refs.~\cite{Kajantie:2026hgd,Chala:2026net} for the recent computation of all four-loop Yang-Mills diagrams at nonzero temperature.} The two-loop contribution $p_2$ has been known since the early days of QCD \cite{Gross:2022hyw}, while the three-loop term $p_3$ was first determined in the seminal work of Freedman and McLerran in 1977 \cite{Freedman:1976ub}. In the present work we determine the four-loop contribution $p_4$, specifically all coefficients in the expansion in Eq.~\eqref{eq:pL}. Up to trivial prefactors, $p_{412}$, $p_{421}$ and $p_{430}$ enter the pressure of cold Quantum Electrodynamics (QED), a computation recently completed in Ref.~\cite{Karkkainen:2026yak}.

We now fix some notation for our perturbative computation. We employ Euclidean four-momenta $P=(P_0,\mathbf{p})$, where the temporal components read $P_0=p_0+i$ for fermions (recall $\mu=1$) and $P_0=p_0$ for bosons. Momenta in curly brackets $\{P\}$ denote fermionic signature (i.e., a temporal component shifted by $i$); a star superscript $\{P^*\}$ is used for momenta shifted by $-i$ instead.\footnote{While vacuum diagrams are invariant under flipping the sign of all the chemical potentials, relative signs within a diagram with two or more quark loops may have real physical effects \cite{Moore:2023glb,Navarrete:2024zgz,Gorda:2025cwu}.} The bosonic integration measure reads
\begin{equation}
\label{eq:bosmeasure}
    \int_{P} \equiv \left( \frac{e^{\gamma_\text{E}}\bar{\Lambda}^2}{4\pi} \right)^{\frac{3-d}{2}} \int_{-\infty}^{\infty} \frac{\text{d}p_0}{2\pi}\int_\mathbf{p}\;, \quad \text{where}\;\int_\mathbf{p}\equiv \int \frac{\text{d}^d\mathbf{p}}{(2\pi)^d},
\end{equation}
and $d\equiv D-1=3-2\varepsilon$ is used to regulate all divergences in loop integrals, in accordance with a strict perturbative expansion. The fermionic integration measure is
\begin{equation}
\label{eq:ferMeasure}
    \int_{\{P\}}f(P_0,\mathbf{p}) \equiv \int_P f(p_0+i,\mathbf{p}).
\end{equation}
The prefactor in Eq.~\eqref{eq:bosmeasure} reflects the use of the $\overline{\text{MS}}$ renormalization scheme, with $\bar{\Lambda}$ the corresponding scale and $\gamma_\text{E}$ the Euler-Mascheroni constant.

Following Refs.~\cite{Karkkainen:2025nkz} and \cite{Navarrete:2024ruu}, (scalar) four-loop vacuum integrals $\mathcal{I}$ contributing to $p_4$ are specified by a list of ten integers
$\mathcal{I}(s_1,\dots,s_{10})$. Each index $s_n$ represents the power of the corresponding massless propagator $1/D_n=1/(P_n\cdot P_n)$ (negative indices reflect the presence of nontrivial numerators), where $P_n$ are linear combinations of loop momenta defined by the basis
\begin{equation}
\label{eq:momentafamily}
    (P_1,\dots,P_{10}) = (P_1,P_2,P_3,P_4,P_1-P_4,P_2-P_4,P_3-P_4,P_1-P_2,P_1-P_3,P_1-P_2-P_3).
\end{equation}
In addition, the first four entries $s_1,\dots,s_4$ carry subscripts encoding the signatures $\eta_1,\dots,\eta_4$ of the loop momenta $P_1,\dots,P_4$, i.e.~their temporal components are shifted by $i\eta_k$ with $\eta_k\in\{0,-1,1,2\}$;\footnote{A specific integral topology appearing at four loops requires $\eta_k=2$. This is however an artifact of the choice of propagator basis made in Eq.~\eqref{eq:momentafamily} and does not reflect any physical effect, i.e. it can be removed by a simple change of variables.} in list notation, we write $+$, $-$, and $++$ for $\eta_k=1,-1,2$, respectively (including on zero entries $s_k=0$ when $P_k$ enters other propagators), and omit the subscript for a bosonic signature ($\eta_k=0$). For example, a representative contribution to $p_4$ is
\begin{equation}
\label{eq:examplelist}
    \mathcal{I}(1,1_+,1_-,1,1,1,1,1,1,-3) \equiv \int_{P_1\{P_2\}\{P_3^*\}P_4} \frac{D^3_{10}}{D_1D_2D_3D_4D_5D_6D_7D_8D_9}.
\end{equation}
Here, $P_1$ and $P_4$ are bosonic momenta, and $P_2$ and $P_3$ are fermionic; the $P_2$ temporal component is shifted by $+i$, while for $P_3$ it is shifted by $-i$.

Throughout this work, we will also make use of an alternative integral basis, which we call the \textit{dotted basis}, where inverse propagators (numerators) are expanded into irreducible dot products of loop momenta. To this end, we define
\begin{equation}
\begin{split}
\label{eq:dottedprops}
    \dot{D}_5 &\equiv P_1 \cdot P_4, \quad \dot{D}_8 \equiv P_1 \cdot P_2, \\
    \dot{D}_6 &\equiv P_2 \cdot P_4, \quad \dot{D}_9 \equiv P_1 \cdot P_3, \\
    \dot{D}_7 &\equiv P_3 \cdot P_4, \quad \dot{D}_{10} \equiv P_2 \cdot P_3.
\end{split}
\end{equation}
For example, in Eq.~\eqref{eq:examplelist} we would write $D_{10}=-D_1+D_8+D_9+2\dot{D}_{10}$ and cancel factors in the numerator against the corresponding denominators. The outcome is a sum of simpler integrals (in the sense of having fewer propagators), and one integral that retains the same propagator structure (i.e., the same integral topology, see Fig.~\ref{fig:4loopmastersector}), which in this case corresponds to
\begin{equation}
    \dot{\mathcal{I}}(1,1_+,1_-,1,1,1,1,1,1,-3) \equiv \int_{P_1\{P_2\}\{P_3^*\}P_4} \frac{\dot{D}^3_{10}}{D_1D_2D_3D_4D_5D_6D_7D_8D_9}.
\end{equation}
This means that negative indices appearing in dotted integrals correspond to numerators as in Eq.~\eqref{eq:dottedprops} (note that $D_i=\dot{D}_i$ for $i=1,2,3,4$). We can equivalently write the pressure in the basis of inverse propagators, which we call the {\it undotted basis}, or that of irreducible dot products, i.e. the dotted basis.

For four-loop contributions that factorize into three-loop pieces, we may use the three-loop momentum basis
\begin{equation}
    (P_1,\dots,P_6) = (P_1,P_2,P_3,P_1-P_2,P_1-P_3,P_2-P_3),
\end{equation}
with the corresponding irreducible products $\dot{D}_4\equiv P_1\cdot P_2$, $\dot{D}_5\equiv P_1\cdot P_3$, and $\dot{D}_6\equiv P_2 \cdot P_3$. Similarly, the momentum basis for two-loop vacuum integrals reads
\begin{equation}
    (P_1,P_2,P_3) = (P_1,P_2,P_1-P_2),
\end{equation}
with $\dot{D}_3\equiv P_1\cdot P_2$. The definition of the dotted propagators being used should be clear from the context, i.e. it is fixed by whether the integral in question has two, three, or four loops.

\section{Integral reduction}
\label{sec:reduction}

The traditional way to approach perturbative calculations at the multi-loop level is to make heavy use of computer programs to generate the Feynman diagrams, carry out algebraic manipulations of various types, and reduce the resulting expressions to a more manageable form. These steps aim to map the corresponding diagrams to a well-defined minimal set of scalar loop integrals, which can then be evaluated either analytically or numerically within dimensional regularization. The purpose of this section is to achieve this mapping for the four-loop contribution $p_4$ in Eq.~\eqref{eq:phardbare} in two steps: (i) by bringing it to a form dubbed \textit{canonical} \cite{Navarrete:2024ruu}; and (ii) by supplementing the result with IBP identities \cite{Chetyrkin:1981qh,Laporta:2000dsw}.

In the present work, we follow the same pipeline as in Ref.~\cite{Navarrete:2024ruu}, with a slight generalization to include fermions with nonzero chemical potentials. We make use of \texttt{Qgraf} \cite{Nogueira:1991ex} to generate the corresponding four-loop vacuum Feynman diagrams, while the insertion of Feynman rules in $R_\xi$ gauges and the evaluation of various tensor contractions and Dirac traces in $D$ dimensions are carried out with the help of the computer algebra package \texttt{FORM} \cite{Davies:2026cci}. The mapping of the resulting scalar integrals to canonical form is achieved by exploiting the invariance of vacuum loop integrals under linear transformations of loop momentum variables, for which \texttt{Mathematica} \cite{Mathematica} code is used. Further simplifications are attained via IBP reduction of $n$-point functions in vacuum. In the following, we provide some detail for each of these steps, and the final outcome for $p_4$.

\subsection{Diagram scalarization}
\label{sec:diagscalarization}

\begin{table}[t]
\centering
\renewcommand{\arraystretch}{1.15}
\begin{tabular}{@{}c c l@{}p{6em}@{}c c l@{}}
\cmidrule[\heavyrulewidth]{1-3}\cmidrule[\heavyrulewidth]{5-7}
Diagram & $s_i$ & Color structures && Diagram & $s_i$ & Color structures \\
\cmidrule{1-3}\cmidrule{5-7}
\dg{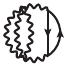} & $-\frac{1}{12}$ & $N_f\,C_A^2$ && \dg{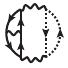} & $+\frac{1}{2}$ & $N_f\{C_A^2,\,C_A C_F\}$ \\[3pt]
\dg{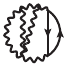} & $-\frac{1}{2}$ & $N_f\,C_A^2$ && \dg{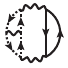} & $+\frac{1}{2}$ & $N_f\,C_A^2$ \\[3pt]
\dg{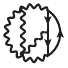} & $-\frac{1}{2}$ & $N_f\,C_A^2$ && \dg{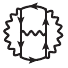} & $-\frac{1}{2}$ & $N_f\{C_A^2,\,C_A C_F,\,C_F^2\}$ \\[3pt]
\dg{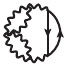} & $-\frac{1}{8}$ & $N_f\,C_A^2$ && \dg{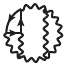} & $-\frac{1}{2}$ & $N_f\,C_A^2$ \\[3pt]
\dg{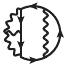} & $-1$ & $N_f\,C_A C_F$ && \dg{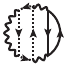} & $+1$ & $N_f\,C_A^2$ \\[3pt]
\dg{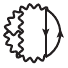} & $-\frac{1}{4}$ & $N_f\,C_A^2$ && \dg{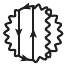} & $-\frac{1}{2}$ & $N_f\,C_A C_F$ \\[3pt]
\dg{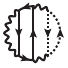} & $+1$ & $N_f\,C_A C_F$ && \dg{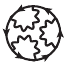} & $-\frac{1}{3}$ & $N_f\,C_F^2$ \\[3pt]
\dg{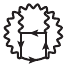} & $-\frac{1}{2}$ & $N_f\,C_A^2$ && \dg{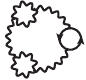} & $-\frac{1}{8}$ & $N_f\,C_A^2$ \\[3pt]
\dg{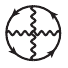} & $-\frac{1}{4}$ & $N_f\,C_A^2$ && \dg{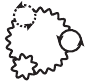} & $+\frac{1}{2}$ & $N_f\,C_A^2$ \\[3pt]
\dg{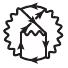} & $-\frac{1}{6}$ & $N_f\{C_A^2,\,C_A C_F,\,C_F^2\}$ && \dg{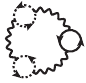} & $-\frac{1}{2}$ & $N_f\,C_A^2$ \\[3pt]
\dg{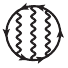} & $-\frac{1}{2}$ & $N_f\,C_F^2$ && \dg{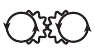} & $+\frac{1}{8}$ & $N_f^2\,C_A$ \\[3pt]
\dg{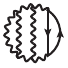} & $-\frac{1}{4}$ & $N_f\,C_A^2$ && \dg{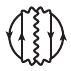} & $+\frac{1}{4}$ & $N_f^2\,C_A$ \\[3pt]
\dg{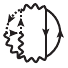} & $+1$ & $N_f\,C_A^2$ && \dg{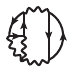} & $+1$ & $N_f^2\,C_A$ \\[3pt]
\dg{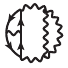} & $-\frac{1}{4}$ & $N_f\{C_A^2,\,C_A C_F\}$ && \dg{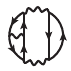} & $+\frac{1}{2}$ & $N_f^2\{C_A,\,C_F\}$ \\[3pt]
\dg{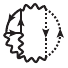} & $+1$ & $N_f\,C_A^2$ && \dg{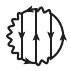} & $+1$ & $N_f^2\,C_F$ \\[3pt]
\dg{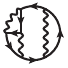} & $-1$ & $N_f\{C_A C_F,\,C_F^2\}$ && \dg{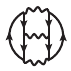} & $+\frac{1}{6}$ & $N_f^2\{C_A,\,C_F\}$ \\[3pt]
\dg{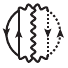} & $+\frac{1}{2}$ & $N_f\,C_A^2$ && \dg{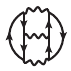} & $+\frac{1}{6}$ & $N_f^2\{C_A,\,C_F\}$ \\[3pt]
\dg{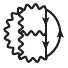} & $-\frac{1}{3}$ & $N_f\,C_A^2$ && \dg{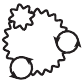} & $+\frac{1}{4}$ & $N_f^2\,C_A$ \\[3pt]
\dg{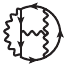} & $-1$ & $N_f\{C_A^2,\,C_A C_F\}$ && \dg{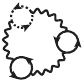} & $-\frac{1}{2}$ & $N_f^2\,C_A$ \\[3pt]
\dg{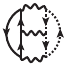} & $+\frac{2}{3}$ & $N_f\,C_A^2$ && \dg{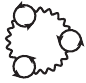} & $-\frac{1}{6}$ & $N_f^3$ \\[3pt]
\cmidrule[\heavyrulewidth]{1-3}\cmidrule[\heavyrulewidth]{5-7}
\end{tabular}

\caption{All non-vanishing diagrams contributing to $p_4$ at zero temperature, with their
symmetry factors $s_i$ and the color structures they contribute to for a general $\mathrm{SU}(N_c)$ group. Wiggly, dotted and full lines represent gluons, ghosts and quarks, respectively.}
\label{tab:diags}
\end{table}

Our evaluation of $p_4$ begins by generating all connected one-particle-irreducible four-loop vacuum Feynman diagrams in QCD with at least one quark loop. As a strong internal cross-check of our setup, we do this in two different ways: by gluing the external lines of all connected graphs contributing to the three-loop gluon self-energy, correcting later for the symmetry factors \cite{Navarrete:2024ruu}; and by following identical steps but for the quark self-energy.\footnote{An alternative approach considered in Ref.~\cite{Navarrete:2024ruu} is to generate two-particle-irreducible skeleton graphs separately from two-particle-reducible ones \cite{Kajantie:2001hv}.} The outcome is two different sets of diagrams with differing momentum routings inside the propagators, both of which represent the same linearly independent set of 52 vacuum graphs.

We sort these diagrams by the number of quark loops, each contributing one power of $N_f$. Eleven diagrams contain at least one purely bosonic tadpole. Such tadpoles are scaleless at zero temperature, so these diagrams vanish in dimensional regularization. One of the two nonplanar diagrams also vanishes by color algebra. Table~\ref{tab:diags} lists the remaining 40 diagrams, their symmetry factors, and the color structures to which they contribute. Sorting contributions by powers of $N_f$ and the group invariants is useful, as ultraviolet and infrared properties work differently in each of these classes. The classification of diagrams based on their divergence properties will be exploited in Section~\ref{sec:intevaluation} to evaluate loop integrals with different methods and perform nontrivial internal checks of our computation.

We proceed by inserting the corresponding Feynman rules and carrying out the color, Dirac, and Lorentz algebra in $D$ dimensions using \texttt{FORM}. We employ $R_\xi$ gauges parametrized by $\xi$ (entering the gluon propagator as $ \delta^{\mu\nu}-\xi P^\mu P^\nu/P^2$), whose cancellation at the end provides a strong check of the reduction procedure. The momentum routings within the graphs are chosen in accordance with our choice of momentum basis in Eq.~\eqref{eq:momentafamily}, resulting in a set of scalar integrals that are in one-to-one correspondence with ordered lists of ten integer numbers that indicate the exponents of the propagators, together with four numbers that specify the coefficient multiplying the chemical potential in each loop momentum (as explained in Section~\ref{sec:setup}). After sorting all contributions by powers of $N_f$, $C_A$ and $C_F$ as in Eq.~\eqref{eq:pL}, the resulting expressions for the four-loop coefficients $p_{4ji}$ have the form
\begin{equation}
\label{eq:p4jiini}
    p_{4ji}(d,\xi) = \sum_{n=1}^{N} b_{4ji,n}(d,\xi)\; \mathcal{I}_n(d),
\end{equation}
where $b_{4ji,n}$ are polynomials in $d$ and $\xi$. At this stage, the number of distinct integrals $N$, the specific form of the loop integrals $\mathcal{I}_n$ and their prefactors $b_{4ji,n}$ depend on the way the vacuum diagrams were generated: connecting gluon self-energy graphs gives $N=156307$, while the quark self-energy method leads to $N=82175$. The integrals $\mathcal{I}_n$ here are expressed using our momentum conventions in Eq.~\eqref{eq:momentafamily}, specifically in the undotted basis.

\subsection{Mapping to canonical form}
\label{sec:algorithm}

The core of our integral reduction program is the algorithm described in Ref.~\cite{Navarrete:2024ruu}, here adapted to accommodate nonzero chemical potentials. This technique was utilized already in Ref.~\cite{Karkkainen:2026yak} to compute the pressure of cold QED to four loops, and in the roadmap towards full QCD in Ref.~\cite{Karkkainen:2025nkz}. Here we briefly describe the algorithm, largely following the discussion in Ref.~\cite{Navarrete:2024ruu}.

Take an $L$-loop vacuum integral $\mathcal{I}$ expressed in the momentum family of Eq.~\eqref{eq:momentafamily} with loop momenta $P$,
in either the dotted or the undotted basis
(although in practice we use the latter). Simple linear relations among integrals $\mathcal{I}$ can be established through reparametrizations of loop momenta, encoded in the form of invertible $L\times L$ shift matrices $S$ acting on $P$. Restricting to linear transformations with unit Jacobian, such shifts leave the loop integration measure $\int_P$ invariant up to changes in the signature vector $\eta$ carrying information on the chemical potentials, inducing equivalence classes directly among the integrands. More precisely, shifts $P\to P'=SP$ map integrands $I(P)$ onto a different but equivalent representation $I'(P')$ for the integral $\mathcal{I}$; changes in signature induced by the shifts can be accounted for simply through $\eta \to \eta'= S\eta$.

\begin{figure}
\centering
    \includegraphics[scale=1.1]{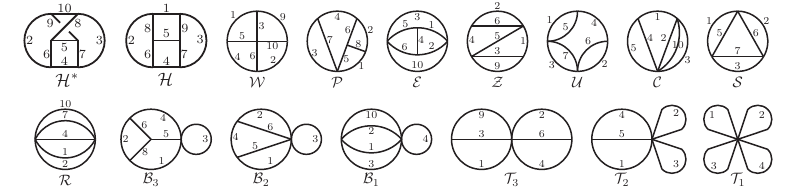}
   \caption{The set of 16 vacuum integral topologies with four loops. Lines represent scalar propagators, either of bosonic or fermionic signature, and vertices are structureless. The numbering in each graph refers to the propagator labeling following our conventions in Eq.~\eqref{eq:momentafamily}.}
    \label{fig:4loopmastersector}
\end{figure}

A systematic application of shifts on a given set of integrands produces large sparse arrays of linear equations with integer coefficients. Upon fixing a specific ordering relation among integrands $I$ and signature vectors $\eta$, one can pick out unique representatives $(I,\eta)$, and map all integrals at hand onto them, the result of which we call canonical form. This removes much of the redundancy in the integral representation and significantly simplifies
the expressions, especially at high loop orders. The representatives in question, which carry information on the topology of the underlying integral, are listed in graphical form in Fig.~\ref{fig:4loopmastersector}, with labels on the lines representing the propagators in Eq.~\eqref{eq:momentafamily}. This set is enlarged by considering all possible oriented fermionic flows within each graph, information carried by different choices of $\eta$.

\subsection{Bare pressure in canonical form}
\label{sec:canonicalform}

Returning to the evaluation of the four-loop hard pressure $p_4$ in Eq.~\eqref{eq:phardbare}, the algorithm described in Section~\ref{sec:algorithm} leads to significant simplifications in the resulting expressions upon adding all contributions together. In Table~\ref{tab:ints}, we display the number of distinct integrals contributing to all color groups within each diagram-generation strategy, separated by a slash. Once the expressions are mapped to canonical form, the two sets of integrals collapse to the same reduced set of integrals shown in the last row of Table~\ref{tab:ints}, upon which all dependence on the gauge parameter $\xi$ cancels. This step serves as a valuable nontrivial check for the correctness of our approach.

\begin{table}[t]
    \centering
    \begin{tabular}{||c|c|c|c|c|c|c|}
       \hline
       \# Ints. & $\;N_f^3\;$ & $\;N_f^2C_A\;$ & $\;N_f^2C_F\;$ & $\;N_fC_A^2\;$ & $\;N_fC_AC_F\;$ & $\;N_fC_F^2\;$ \\
       \hline \hline
       $\xi^0$ & 132/132 & 2229/1923 & 958/1177 & 5975/3244 & 2841/2402 & 890/921 \\
       \hline
       $\xi^1$ & 205/205 & 7428/5764 & 2054/2388 & 34554/17102 & 11507/9406 & 2209/2053 \\
       \hline
       $\xi^2$ & 173/173 & 9461/6860 & 2452/2511 & 72831/33946 & 17340/13709 & 2949/2611 \\
       \hline
       $\xi^3$ & 125/125 & 5507/3537 & 1080/906 & 75344/31325 & 10951/8019 & 1300/1220 \\
       \hline
       $\xi^4$ & - & 2632/1553 & - & 44618/16220 & 3491/2215 & - \\
       \hline
       $\xi^5$ & - & - & - & 20036/4799 & - & - \\
       \hline
       \hline
      $\xi^0$ & 18 & 50 & 48 & 65 & 55 & 45 \\
\hline
    \end{tabular}
    \caption{First six rows: The number of distinct integrals in each group-theory sector $p_{4ji}$, as produced by our two different diagram-generation strategies: the numbers on the left by connecting gluon self-energies, and the numbers on the right through quark self-energies. Last row: The same integrals in canonical form after the reduction step of Section~\ref{sec:algorithm}, with identical outcomes for the two initial sets of integrals. All dependence on $\xi$ cancels within each separate color structure.}
    \label{tab:ints}
\end{table}

As a result, the total number of undotted integrals that need evaluation is reduced from $N$ in Eq.~\eqref{eq:p4jiini} to 114; when mapped to the dotted basis of Eq.~\eqref{eq:dottedprops} by expanding inverse propagators, the corresponding number is 106 (in what follows, we express all integrals in the dotted basis of propagators). The resulting integrals are now expressed in canonical form, and are independent in the sense of invariance under reparametrizations of loop momenta.\footnote{A truly minimal, independent set of \textit{master integrals} can only be reliably determined in vacuum, where integration-by-parts identities \cite{Chetyrkin:1981qh,Laporta:2000dsw} are required. Although still applicable in a medium \cite{Nishimura:2012ee,Osterman:2023tnt}, they are less powerful and do not necessarily lead to a minimal basis in the same sense as in vacuum \cite{Smirnov:2010hn}.} Each of these integrals can be assigned to a specific topology in Fig.~\ref{fig:4loopmastersector} as described in Section~\ref{sec:algorithm}. Graphs in this figure carry useful information on the substructure of a given four-loop vacuum integral; for example, topologies $\mathcal{T}_{1,2,3}$ factorize into two- and one-loop factors, which are trivial to compute analytically in $d$~\cite{Osterman:2023tnt}. This and other properties will be exploited for the evaluation of the integrals in Section~\ref{sec:intevaluation}.

Before evaluating the remaining integrals, we use IBP identities to reduce the set further. These are particularly powerful within integral topologies featuring insertions of bosonic $n$-point functions, which are in vacuum.

\subsection{Integration by parts}

Although IBP relations are much more powerful in the vacuum as compared to hot and/or dense settings, they can meaningfully be exploited to provide additional linear relations among our set of cold and dense vacuum integrals. Having the integrand canonicalization algorithm and ordering relations already in place, as described above, such additional linear relations can then be utilized to further reduce the set of integrals to be evaluated for the $p_{4ji}$ of Eq.~\eqref{eq:p4jiini}, or to provide analytic cross-checks between existing evaluations. The price to pay is that the coefficient functions multiplying the reduced set of integrals might then be rational functions (instead of just polynomials) in $d$, such that care has to be taken to ensure that e.g.\ no spurious poles are introduced in the prefactors that would necessitate higher $\epsilon$ order expansions of the integrals.

In the same way that the canonicalization algorithm described above has exploited linear relations of the type $0=\mathcal{I}-(S\circ\mathcal{I})$ where the $S$ are $4\times 4$ unimodular shift matrices understood to act on the loop integration momenta $\{P_1,\dots,P_4\}$, we can add additional linear relations of the type $0=\partial_{P_j^\alpha}\,P_k^\alpha\circ\mathcal{I}$ to the system, where the IBP operator acts on the integrand, and the zero is due to vanishing boundary terms when integrating such total derivatives. This enlarged system of linear equations then naturally leads to a reduced set of free variables, or master integrals.

Concretely, introducing the shifted loop momenta $\tilde P_k = P_k + i\eta_k U$ with timelike $U=(1,\vec 0)$ (recall we had set the chemical potential $\mu=1$), one can form the standard set of sixteen four-loop IBP relations as
\begin{equation}
\label{eq:fullIBP}
0 = \partial_{P_j^\alpha}\,\tilde P_k^\alpha \circ \mathcal{I}
\quad (\mbox{for}~~j,k\in\{1,\dots,4\})\;,
\end{equation}
which (after evaluating the derivative and re-expressing numerator factors in terms of inverse propagators) results in a linear combination of integrals $\mathcal{I}$ with modified propagator exponents. Two comments are in order. First, since each dense integral carries a fermionic signature vector $\eta$ that keeps track of the shifts of the temporal loop momentum components, see Eq.~\eqref{eq:ferMeasure}, we have to generalize the class of integrals $\mathcal{I}$ in order to account for numerator factors of the form $U^\alpha\tilde P_k^\alpha$. This then introduces an additional set of four non-negative integer exponents (say, $\vec a$) attached to each integral, and the integrals we are interested in correspond to the specific case that all exponents of these additional numerator factors are zero. Second, we have to avoid using relations that hit shifted fermionic integration contours with derivatives $\partial_{P_j}$, since otherwise the boundary terms do not vanish \cite{Gorda:2022yex} and hence Eq.~\eqref{eq:fullIBP} ceases to hold. Although this could be alleviated by (re-) introducing the temperature $T$ as a regulator \cite{Osterman:2023tnt} and taking $T\rightarrow0$ in the end, one would generate relations for integrals beyond the closed class of our $\mathcal{I}$ for which even the existence of a basis is not clear.

For the cases when the full IBP relations of Eq.~\eqref{eq:fullIBP} cease to hold, it is useful to separate the spatial-only derivatives
\begin{equation}
\label{eq:spatialIBP}
0 = \partial_{P_j^\alpha}\,\big(\delta^{\alpha\beta}-U^\alpha U^\beta\big)\tilde P_k^\beta \circ \mathcal{I} \;,
\end{equation}
where again we understand the set of integrals to be generalized by four integers $\vec a$ tracking the exponents of numerator factors $U^\alpha\tilde P_k^\alpha$. This set of relations then avoids hitting shifted contours by construction, and can be applied generally.
Finally, one more generic type of linear relations among our integrals follows from dimensional analysis as
\begin{equation}
\label{eq:dimRel}
0 = \Big(4D+\sum_j a_j-2\sum_n s_n-\mu\partial_\mu\Big)\circ \mathcal{I} \;,
\end{equation}
where $s_n$ ($n=1,\dots,10$) are the integral's propagator powers, and for taking the derivative with respect to the chemical potential $\mu$ one simply reinstalls it in the fermionic shifts such as in Eq.~\eqref{eq:ferMeasure}, i.e.\ $\tilde P_k=P_k+i\eta_k\mu U$.

For an indication of how this works, at least for a restricted set of cold and dense integrals, let us focus on a subset of 2-fermion-line four-loop dense vacuum integrals relevant to our calculation, and show how they IBP-reduce to just a few master integrals.
In particular, consider the class of integrals (recall the notation of Eq.~\eqref{eq:examplelist})
\begin{equation}
\label{eq:IBPclass}
\mathcal{I}(s_1,s_2,1_+,s_4,s_5,s_6,1,s_8,s_9,s_{10})\,\Big|_{s_9\le0,\,s_{10}\le0} \;,
\end{equation}
which corresponds to the topology labeled $\mathcal{P}$ in Fig.~\ref{fig:4loopmastersector}, with a single fermion bubble (lines 3 and 7), hence potentially contributing to the $N_f$ term of the pressure. Its structure can therefore be understood as a fermion bubble with a two-loop bosonic self-energy insertion, for the latter of which the full IBP relations are applicable since the bosonic subdiagram does not contain shifted temporal integration contours. Applying the relations of Eq.~\eqref{eq:fullIBP} with $j=1,2$ then allows us to IBP-reduce the subdiagram, resulting in reduction relations such as
\begin{equation}
\label{eq:IBPexample}
\mathcal{I}(1,1,1_+,1,1,1,1,1,-2,0) = 
-\frac{D(D-3)}{2(D-4)(D-1)}\,\dot{\mathcal{I}}_{20}
+\frac{2D(D-3)(D-2)}{(D-4)^2(D-1)}\,\dot{\mathcal{I}}_{25}\;,
\end{equation}
mapping the initial 8-propagator integral with numerator to two much simpler numerator-free 6-propagator integrals. We have expressed the result in terms of the set of master integrals collected in Table~\ref{tab:fourloopcoefficients}. Incidentally, both master integrals appearing on the right-hand side of Eq.~\eqref{eq:IBPexample} can be expressed analytically in terms of Gamma functions, using known evaluations of massless one-loop propagator integrals as well as the massless fermionic two-loop zero-temperature dense vacuum sunset (see, e.g.\ Eq.~(D.27) of \cite{Osterman:2023tnt}). We use these analytic evaluations for deriving higher-order terms when needed, cf.\ Eqs.~\eqref{eq:higherOrder20} and~\eqref{eq:higherOrder25}.

While the IBP relations act most elegantly on the set of integrals $\mathcal{I}$ in our undotted notation, in a final step we simply reduce the resulting equations to the dotted convention $\dot{\mathcal{I}}$, which just amounts to a linear basis transformation for the cases with numerator factors.
The outcome of the reductions considered in this section is the set of 78 integrals listed in Table~\ref{tab:fourloopcoefficients}, which we call \textit{master integrals} here. In terms of these, the four-loop coefficients in Eq.~\eqref{eq:pL} read
\begin{equation}
\label{eq:p4dotted}
    p_{4ji}(d) = \sum_{n=1}^{78} \dot{c}_{4ji,n}(d) \;\dot{\mathcal{I}}_n(d).
\end{equation}
The coefficients $\dot{c}_{4ji,n}$, which are now rational functions in $d$, are listed in Appendix~\ref{app:coeffs}, and a discussion about the properties of our master integrals $\dot{\mathcal{I}}_n$ and the techniques we use to evaluate them is presented in the following section.

As further checks of our procedure, we have generated the corresponding two- and three-loop pressure contributions $p_2$ and $p_3$, and reduced them to canonical form. The resulting expressions can be found in Appendix~\ref{app:p2p3}, and are seen to agree with previous computations in cold and dense QCD \cite{Vuorinen:2003fs}.

\section{Integral evaluation}
\label{sec:intevaluation}

To evaluate the pressure coefficients $p_{4ji}$ in Eq.~\eqref{eq:p4dotted} up to and including the constant term in the Laurent expansion in $\varepsilon$, we need the 78 four-loop master integrals to the required orders. While most masters are not needed beyond the constant term in $\varepsilon$, divergent prefactors multiplying integrals $\dot{\mathcal{I}}_{20}$ and $\dot{\mathcal{I}}_{25}$ imply that these are required up to and including $O(\varepsilon)$ and $O(\varepsilon^2)$ terms, respectively. Lower-loop integrals also enter the subtraction of UV subdivergences and the renormalization of the coupling: two-loop and three-loop integrals are generally required up to and including $O(\varepsilon^2)$ and $O(\varepsilon)$, respectively.\footnote{With a suitable choice of master integrals, the dependence on these higher-order coefficients cancels exactly in the renormalized pressure at $O(g^6)$.} Appendix~\ref{app:resultsmasters} lists the $\varepsilon$-expansions of the two-, three-, and four-loop masters at the orders specified above. In Section~\ref{sec:IRdiv} we examine the soft limits of the master integrals and describe how we treat IR divergences, including the local subtractions used for numerical integration. We then present our methods for evaluating the master integrals in Section~\ref{sec:mastereval}. Finally, in Section~\ref{sec:checks} we summarize the validation checks, numerical precision, and computational cost of the master-integral evaluation.

\subsection{Treatment of infrared singularities}
\label{sec:IRdiv}

In the diagrammatic expansion of $p_4$ in Section~\ref{sec:diagscalarization}, each closed quark loop carries a factor of $N_f$. Each diagram with a single quark loop is free of medium-induced IR divergences, although it can exhibit spurious IR divergences of vacuum origin. In diagrams with two or three quark loops, gluon self-energies and vertices receive medium contributions that survive when the external gluon momenta become soft. These soft limits match onto the corresponding self-energies and vertices of the HTL effective theory. In Ref.~\cite{Karkkainen:2025nkz}, we isolated the medium-induced IR poles in the $N_f^2$ and $N_f^3$ contributions to the hard pressure $p_4$ and verified their exact cancellation against the corresponding poles in the soft and mixed contributions~\cite{Gorda:2021znl,Gorda:2023mkk},  serving as a strong internal check of our calculation.\footnote{We remind the reader that, in our calculation of the \textit{hard} contribution to the pressure, we make use of strict perturbation theory. This means that IR divergences can be treated within dimensional regularization on the same footing as UV ones, i.e. $\varepsilon_\text{UV}=\varepsilon_\text{IR}\equiv\varepsilon$.}

After the diagram reduction, the number of closed fermion loops in a scalar master integral no longer determines the flavor sector in which it appears. For example, $\dot{\mathcal{I}}_8$ contains two closed fermion loops, a tadpole and a two-propagator loop, yet it contributes to terms both linear and quadratic in $N_f$ in Eq.~\eqref{eq:p4dotted}. Its logarithmic IR divergence arises when the momentum $P_3$ of a squared propagator in a vacuum subintegral becomes soft. A pole in the reduced expression can also originate from a UV divergence of a master or from its reduction coefficient. To determine which masters are IR divergent, we examine how the integrand and the integration measure scale in each soft momentum region.

This power counting identifies 13 IR-divergent masters among the 78 in our basis. Eleven of them, $\dot{\mathcal{I}}_n$ with $n=3,5,8,12,13,15,17,30,32,33,34$, belong to the topologies $\mathcal{T}_2$, $\mathcal{B}_1$, $\mathcal{B}_2$, and $\mathcal{U}$ of Fig.~\ref{fig:4loopmastersector} and diverge when the momentum carried by a squared or cubed bosonic propagator becomes soft. The remaining two, $\dot{\mathcal{I}}_{75}$ and $\dot{\mathcal{I}}_{77}$, have topology $\mathcal{H}$ and diverge logarithmically when the three bosonic momenta exchanged between the two quark loops become soft simultaneously.

In an analytic evaluation, we can keep $d=3-2\varepsilon$ throughout the integration. For numerical integration at $d=3$, we first isolate the IR divergence. In $\dot{\mathcal{I}}_{15}$, for example, a squared bosonic propagator carries the common external momentum $P_4$ of two one-loop self-energies. For the term containing the product of their matter parts, we subtract its leading behavior at $|P_4|\ll\mu$ multiplied by a UV-damping factor $\mu^2/(P_4^2+\mu^2)$ so that the subtraction remains UV finite. We then integrate the remainder numerically at $d=3$ and add back the integral of the subtraction term evaluated in dimensional regularization, giving the bare result for the integral in question as a Laurent series in $\varepsilon$.

For $\dot{\mathcal{I}}_{75}$ and $\dot{\mathcal{I}}_{77}$, we perform the loop-energy integrations with dLTD and construct the IR counterterm directly in the remaining spatial momenta. We retain the leading term of the UV-subtracted integrand as $\mathbf{p}_1$ and $\mathbf{p}_4$ are scaled to zero together. This soft approximation is itself logarithmically divergent at large momenta, so we subtract its UV behavior with a second counterterm that is integrable in the IR. The resulting spatial integral is finite and can be evaluated numerically at $d=3$. In Appendix~\ref{app:bugblatterIR} we give the counterterms and show how their dimensionally regulated integrals enter the reconstruction of each master.

\subsection{Methods for evaluating the master integrals}
\label{sec:mastereval}

The first seven four-loop masters factorize into one- and two-loop integrals, all computable analytically in $d$ dimensions: the $\mathcal{T}_1$ masters $\dot{\mathcal{I}}_1$ and $\dot{\mathcal{I}}_2$ are products of four fermionic tadpoles that are trivial to compute; the $\mathcal{T}_2$ masters $\dot{\mathcal{I}}_3$--$\dot{\mathcal{I}}_6$ contain two tadpoles and a two-loop sunset integral that can be reduced to one-loop factors using the techniques of Ref.~\cite{Osterman:2023tnt}; and the $\mathcal{T}_3$ master $\dot{\mathcal{I}}_7$ is a product of two sunsets, easily computed with the same methods. When multiplying the Laurent expansions of all contributions, a pole in one factor can bring higher-order terms of another into the finite part, i.e. $1/\varepsilon^n\times \varepsilon^n=O(1)$. In $\dot{\mathcal{I}}_3$, for example, the sunset has a double pole, and therefore we need the product of one-loop tadpoles up to and including the $O(\varepsilon^2)$ terms. For all masters with topologies $\mathcal{B}_1$ ($\dot{\mathcal{I}}_8$--$\dot{\mathcal{I}}_{10}$) and $\mathcal{B}_2$ ($\dot{\mathcal{I}}_{11}$--$\dot{\mathcal{I}}_{19}$), a single (finite) fermionic tadpole factors out, leaving a three-loop integral of mass dimension two whose expansion in $\varepsilon$ is required up to and including the constant term. With all known three-loop integrals from the literature being of mass dimension four~\cite{Vuorinen:2003fs}, our calculation requires new results at this loop order. These are usually practical to evaluate using the analytic or semi-analytic methods we describe below.

For nonfactorizing four-loop masters, analytic or semi-analytic evaluation is currently most straightforward in two cases: integrals with one-loop self-energy subgraphs, such as those with topologies $\mathcal{S}$ and $\mathcal{U}$; and integrals with three or fewer fermionic propagators, such as $\dot{\mathcal{I}}_{25}$ and $\dot{\mathcal{I}}_{27}$ in topology $\mathcal{C}$ or $\dot{\mathcal{I}}_{76}$ in topology $\mathcal{H}$. For topologies with a more intricate substructure or more fermionic propagators, existing methods rapidly become much more demanding. One method relies on evaluating the vacuum and matter parts of self-energies at fixed external momentum. By rotational invariance, its scalar components depend only on the external energy and the magnitude of the spatial momentum, and thus the self-energy enters the rest of the integral as a function of just two variables. The three-loop factors of the $\mathcal{B}_2$ masters all have the same substructure: in $\dot{\mathcal{I}}_{15}$, for example, two one-loop self-energies share the external momentum $P_4$; subtracting the soft limit of the product of their matter parts, as described in Section~\ref{sec:IRdiv}, leaves a two-dimensional integral over the magnitude of $P_4$ and its angle with the Euclidean time axis, which can be evaluated to high precision with standard numerical tools. Finite-density cutting rules~\cite{Ghisoiu:2016swa} offer a second route, since the vacuum amplitudes left by the cuts can depend on a single scalar product of the on-shell fermionic momenta. For the $\mathcal{S}$ master $\dot{\mathcal{I}}_{20}$ and the $\mathcal{C}$ master $\dot{\mathcal{I}}_{25}$, both the vacuum amplitudes left by the cuts and the subsequent phase-space integrals over the Fermi sphere can be evaluated in closed form~\cite{Karkkainen:2025nkz}. Expanding the resulting gamma functions in $\varepsilon$ gives the higher-order coefficients reported in Appendix~\ref{app:resultsmasters}.  Appendix~\ref{app:cuttingrules} gives a more involved example for the $\mathcal{H}$ master $\dot{\mathcal{I}}_{76}$. We exploit the symmetry between two cuts and use Mellin--Barnes representations to evaluate the vacuum
amplitudes.

For the most complicated masters, such as most of those in topologies $\mathcal{W}$, $\mathcal{H}$, and $\mathcal{H}^*$, applying these methods systematically becomes too cumbersome in practice with current tools. We evaluate such masters numerically with dLTD~\cite{Navarrete:2024zgz,Karkkainen:2025nkz,Seppanen:2025owq}, which does not rely on any particular substructure. For the $\mathcal{H}$ and $\mathcal{H}^*$ masters, we first decompose the cubic numerators as described in Appendix~\ref{app:masterdecompositions}. dLTD performs all loop-energy integrations analytically by residues, leaving an integrand in the spatial loop momenta. Local UV counterterms make this integrand integrable at $d=3$. We construct them with Bogoliubov's $R$-operation~\cite{Bogoliubov:1957gp,Hepp:1966eg,Zimmermann:1969jj} in its local form~\cite{Capatti:2022tit}, in which each counterterm replaces a UV-divergent subgraph by its large-momentum Taylor expansion up to its superficial degree of divergence, evaluated in vacuum with a common auxiliary mass $m_{\mathrm{UV}}$ in all its propagators to keep the counterterm IR finite. Using rotational invariance to integrate out the overall orientation reduces the subtracted four-loop spatial integral to nine dimensions, which we evaluate by Monte Carlo integration with \texttt{Symbolica}~\cite{Symbolica}. We integrate the counterterms analytically in dimensional regularization and add them back. Since $m_{\mathrm{UV}}$ is the only scale of the expanded subgraphs, the integrated counterterms are products of massive vacuum tadpoles, which we evaluate with \texttt{vakint}~\cite{vakint}, and lower-loop integrals over the remainder of the graph. Apart from $\dot{\mathcal{I}}_{75}$ and $\dot{\mathcal{I}}_{77}$, these masters are IR finite, so the UV counterterms suffice. For these two, we also subtract the local IR counterterms described in Section~\ref{sec:IRdiv} and Appendix~\ref{app:bugblatterIR}.

\subsection{Validation, numerical precision, and computational cost}
\label{sec:checks}

To validate the integral evaluations, at least one integral in each contributing planar topology of Fig.~\ref{fig:4loopmastersector} was computed independently with more than one of the methods in Section~\ref{sec:mastereval}, and in every case the results agree within uncertainties. Appendix~\ref{app:cuttingrules} illustrates such a cross-check with the cutting-rules evaluation of the nine-propagator $\mathcal{H}$ master $\dot{\mathcal{I}}_{76}$, which confirms the dLTD result. For the dLTD evaluations, we also verified within uncertainties that the reconstructed masters are independent of the auxiliary mass $m_{\mathrm{UV}}$ entering the local UV counterterms and, for $\dot{\mathcal{I}}_{75}$ and $\dot{\mathcal{I}}_{77}$, of the auxiliary mass $m_{\mathrm{IR}}$ introduced in Appendix~\ref{app:bugblatterIR}, where Table~\ref{tab:bugblatterMassCheck} shows this comparison explicitly. This cancellation checks the local counterterms against their dimensionally regulated integrals and provides an internal test in particular for masters without an independent evaluation, including the nonplanar $\mathcal{H}^*$ master $\dot{\mathcal{I}}_{78}$ and the IR-subtracted $\mathcal{H}$ masters. Furthermore, the IR-finite difference $\dot{\mathcal{I}}_{75}-\dot{\mathcal{I}}_{77}$ is consistent with the earlier evaluation of the phase-quenched pressure difference in Ref.~\cite{Navarrete:2024zgz}.

Of the 78 four-loop masters in Table~\ref{tab:fourloopcoefficients}, 17 are known analytically, while the remaining 61 have numerical $O(\varepsilon^0)$ parts obtained either from low-dimensional quadratures or from dLTD Monte Carlo integration with \texttt{Symbolica}; for the Monte Carlo evaluations, the quoted errors represent $1\sigma$ statistical uncertainties. Because individual masters enter the pressure sectors $p_{4ji}$ with widely varying weights, we allocated Monte Carlo statistics according to each master's propagated impact on the renormalized color sectors (Section~\ref{sec:renormalization}) and on the final N3LO coefficient $c_0$ (Section~\ref{sec:c0}, Fig.~\ref{fig:c0_contributions}). For example, six masters ($\dot{\mathcal{I}}_{53}$, $\dot{\mathcal{I}}_{54}$, $\dot{\mathcal{I}}_{59}$, $\dot{\mathcal{I}}_{65}$, $\dot{\mathcal{I}}_{67}$, and $\dot{\mathcal{I}}_{73}$) carry an overall factor of $(d-3)$ in every color sector in which they appear and do not enter the decompositions of Appendix~\ref{app:masterdecompositions}, so their $O(\varepsilon^0)$ parts drop out of the renormalized pressure at $O(\varepsilon^0)$. Finally, the numerical entries of Table~\ref{tab:fourloopcoefficients} are not all statistically independent: through the numerator decompositions $\dot{\mathcal{I}}_j=\dot{\mathcal{I}}_j^{\mathrm{loc}}+\dot{\mathcal{I}}_j^{\mathrm{cont}}$ of Appendix~\ref{app:masterdecompositions}, the four nine-propagator masters $\dot{\mathcal{I}}_{75}$--$\dot{\mathcal{I}}_{78}$ depend on lower masters, while $\dot{\mathcal{I}}_{75}$ and $\dot{\mathcal{I}}_{77}$ also share the integrated IR counterterm $\dot{\mathcal{I}}_j^{\mathrm{IR,UV}}$ of Appendix~\ref{app:bugblatterIR}. To account for these correlations, we propagate uncertainties to the pressure sectors and $c_0$ directly from the underlying independent numerical integrations rather than treating the 78 rows of Table~\ref{tab:fourloopcoefficients} as uncorrelated.

The dLTD numerical integrations were performed on computing clusters, requiring about $1.1\times 10^6$ CPU core-hours in total across production, validation, and auxiliary runs, of which roughly $5.6\times 10^5$ core-hours went into the production runs entering Table~\ref{tab:fourloopcoefficients}. The cost per Monte Carlo sample grows rapidly with the propagator count, the numerator rank, nonplanarity, and the presence of local IR counterterms, while the total cost per master also depends on the target statistics. For the production runs, the IR-finite six-propagator ($\mathcal{S}$, $\mathcal{C}$) and seven-propagator ($\mathcal{U}$, $\mathcal{E}$, $\mathcal{Z}$) masters required about $10^2$ and $1.5\times 10^2$--$1.6\times 10^3$ core-hours each, respectively (with $4\times 10^8$--$3\times 10^9$ samples), together accounting for less than $3\%$ of the production budget. By contrast, the eight-propagator $\mathcal{P}$ and $\mathcal{W}$ masters dominated the total cost (about $86\%$ of the production budget), requiring $7\times 10^2$--$1.2\times 10^5$ core-hours and up to $7\times 10^9$ samples per master ($\dot{\mathcal{I}}_{58}$ alone required $1.2\times 10^5$ core-hours). Per sample, the most demanding evaluation was the nonplanar nine-propagator $\dot{\mathcal{I}}_{78}^{\mathrm{loc}}$, which took $2.5\times 10^4$ core-hours for $1.9\times 10^8$ samples (roughly $500$ times slower per sample than the six-propagator masters). Within topology $\mathcal{H}$, local IR counterterms increased the per-sample cost by a factor of $2.5$--$3$: the IR-subtracted $\dot{\mathcal{I}}_{75}^{\mathrm{loc}}$ and $\dot{\mathcal{I}}_{77}^{\mathrm{loc}}$ took $1.8\times 10^4$--$1.9\times 10^4$ core-hours each ($7\times 10^8$--$8\times 10^8$ samples), compared with $3.6\times 10^3$ core-hours ($4\times 10^8$ samples) for the IR-finite $\dot{\mathcal{I}}_{76}^{\mathrm{loc}}$.

\section{Hard pressure to \texorpdfstring{$O(\alpha_s^3)$}{O(alpha\_s\string^3)}}
\label{sec:renormalization}

Having evaluated the master integrals to the required orders in $\varepsilon$, we can now
compute all six color sectors contributing to $p_4$. We illustrate the procedure with the $N_f^2
C_F$ sector. From Eq.~\eqref{eq:p4dotted}, it reads
\begin{align}
p_{421} &= 2(d-5)(d-1)\,\dot{\mathcal{I}}_{3} - (d-1)^2\,\dot{\mathcal{I}}_{4} + 8(d-1)\,\dot{\mathcal{I}}_{5} - 2(d-1)^2\,\dot{\mathcal{I}}_{6} \notag \\
&\quad + \frac{1}{6}\left(6d^2-51d+55\right)\dot{\mathcal{I}}_{7} - 4(d-1)\,\dot{\mathcal{I}}_{8} + (d-1)^2\,\dot{\mathcal{I}}_{10} - \left(d^2-14d+17\right)\dot{\mathcal{I}}_{11} \notag \\
&\quad - 12(d-1)\,\dot{\mathcal{I}}_{12} - 8(d-1)\,\dot{\mathcal{I}}_{14} + 16(d-1)\,\dot{\mathcal{I}}_{15} + 2(d-3)^2\,\dot{\mathcal{I}}_{16} + 4(d-1)^2\,\dot{\mathcal{I}}_{17} \notag \\
&\quad - 2(d-9)\,\dot{\mathcal{I}}_{21} + \frac{1}{6}\left(3d^2-18d+23\right)\dot{\mathcal{I}}_{22} + \frac{1}{3}(5-3d)\,\dot{\mathcal{I}}_{24} - \frac{1}{2}\left(2d^2-17d+69\right)\dot{\mathcal{I}}_{26} \notag \\
&\quad - \frac{1}{6}\left(6d^2-45d+37\right)\dot{\mathcal{I}}_{28} + 8(d-9)\,\dot{\mathcal{I}}_{29} - 2(d-1)\,\dot{\mathcal{I}}_{31} + 8(d-1)\,\dot{\mathcal{I}}_{33} \label{eq:p421} \\
&\quad + 2(d+1)\,\dot{\mathcal{I}}_{36} + (3d-1)\,\dot{\mathcal{I}}_{43} + 8\,\dot{\mathcal{I}}_{44} + \frac{2}{3}(3d+35)\,\dot{\mathcal{I}}_{45} + \frac{64}{3}\,\dot{\mathcal{I}}_{46} + \frac{128}{3}\,\dot{\mathcal{I}}_{47} + 32\,\dot{\mathcal{I}}_{48} \notag \\
&\quad + \frac{2}{3}\left(3d^2-12d+41\right)\dot{\mathcal{I}}_{50} - \frac{2}{3}(15d+23)\,\dot{\mathcal{I}}_{51} - \frac{128}{3}\,\dot{\mathcal{I}}_{52} - 8(d-1)\,\dot{\mathcal{I}}_{58} + 8(d-3)\,\dot{\mathcal{I}}_{59} \notag \\
&\quad - 2(3d-5)\,\dot{\mathcal{I}}_{61} + 16\,\dot{\mathcal{I}}_{62} + 2(3d-5)\,\dot{\mathcal{I}}_{70} - 16\,\dot{\mathcal{I}}_{71} - \frac{64}{3}\,\dot{\mathcal{I}}_{75} + \frac{64}{3}\,\dot{\mathcal{I}}_{77}. \notag
\end{align}

Expanding in $d=3-2\varepsilon$ and inserting the results listed in Table~\ref{tab:fourloopcoefficients} for our master integrals, we obtain the bare
result
\begin{equation}
    p_{421} = \frac{1}{(4\pi)^8}\left( \frac{\bar{\Lambda}}{2} \right)^{8\varepsilon} \left[ \frac{1}{3\varepsilon}\left( 932-80\pi^2 \right) + 152.5(35) \right]+ O(\varepsilon).
\end{equation}

Next, this result needs to be renormalized. To this end, we replace the bare coupling $g^2$ in Eq.~\eqref{eq:phardbare} by $g^2=Z^2_g g^2_\text{R}$, where $g_\text{R}=g_\text{R}(\bar{\Lambda})$ is the renormalized gauge coupling evaluated at the $\overline{\text{MS}}$ scale $\bar{\Lambda}$, and the renormalization constant is
\begin{equation}
    Z_g^2 = 1+\frac{\beta_0}{\varepsilon}\frac{g^2_\text{R}}{(4\pi)^2} + \left(\frac{\beta_1}{2\varepsilon}+\frac{\beta_0^2}{\varepsilon^2}\right)\frac{g^4_\text{R}}{(4\pi)^4}+O(g^6_\text{R}),
\end{equation}
with the one- and two-loop beta-function coefficients reading \cite{Herzog:2017ohr}
\begin{equation}
\begin{split}
    \beta_0 &= -\frac{11}{3}C_A+\frac{2}{3}N_f, \\
    \beta_1 &= -\frac{34}{3}C_A^2 +\frac{10}{3}N_fC_A+2N_fC_F.
\end{split}
\end{equation}
We write the renormalized hard pressure as
\begin{equation}
    p_\text{hard}^\text{R} = p_1 + g^2_\text{R} \,p_2^\text{R} + g^4_\text{R}\,p_3^\text{R} + g^6_\text{R}\,p_4^\text{R} + O(g^8_\text{R}),
\end{equation}
where the pressure coefficients are expressed in terms of renormalized color sectors $p^\text{R}_{Lji}$, see Eq.~\eqref{eq:pL}. Collecting the relevant color factors together, the renormalized expression for $p_{421}$ yields
\begin{equation}
    p_{421}^\text{R} = \frac{1}{(4\pi)^4}\frac{1}{\varepsilon}\,p_{210} + \frac{4}{3}\frac{1}{(4\pi)^2}\frac{1}{\varepsilon}\,p_{311} + p_{421}.
\end{equation}

Finally, to get the result correctly to $O(\varepsilon^0)$, we require the two- and three-loop contributions up to and including $O(\varepsilon^2)$ and $O(\varepsilon)$ terms, respectively. These are listed in Eq.~\eqref{eq:p2p3epsilon}; inserting the results leads to
\begin{equation}
\label{eq:p421R}
    p_{421}^\text{R} = \frac{1}{(4\pi)^8} \left[ \frac{1}{\varepsilon}\left( 352-\frac{80}{3}\pi^2 \right)+\left(\frac{8224}{3}-\frac{640}{3}\pi^2\right)\ln \frac{\bar{\Lambda}}{2}+ 398.7(35) \right]  + O(\varepsilon).
\end{equation}
Renormalization has removed all ultraviolet divergences, and the residual pole in $\varepsilon$ is identified as being of infrared origin. This soft divergence was already extracted in Ref.~\cite{Karkkainen:2025nkz} by studying the infrared structure of individual loop integrals using various HTL functions; here we have confirmed these results through a direct evaluation of loop integrals in $d=3-2\varepsilon$. With the appropriate normalization, the pole and logarithm match the prediction of Ref.~\cite{Gorda:2023mkk}, and renormalization-group invariance at this order is confirmed.

It is a straightforward exercise to repeat this procedure for the other color sectors. With the same normalizations, the renormalized expressions for the remaining pressure coefficients entering at four loops are the following:
\begin{equation}
\begin{split}
    p^\text{R}_{410}&= \frac{1}{(4\pi)^8} \left( -\frac{1936}{9}\ln^2\frac{\bar{\Lambda}}{2}-\frac{27440}{27}\ln\frac{\bar{\Lambda}}{2}-1169.4(10)\right) + O(\varepsilon), \\
    p^\text{R}_{411}&= \frac{1}{(4\pi)^8} \left( \frac{1496}{3}\ln\frac{\bar{\Lambda}}{2}+975.7(30) \right) + O(\varepsilon), \\
    p^\text{R}_{412}&= \frac{1}{(4\pi)^8} \left( -357.3(26) \right) + O(\varepsilon), \\
    p^\text{R}_{420}&= \frac{1}{(4\pi)^8} \left[ \frac{88}{3\varepsilon^2}+\frac{8}{9\varepsilon}\left( 132\ln\frac{\bar{\Lambda}}{2}-127-6\kappa_\text{IR}+20\pi^2\right)+\frac{1760}{9}\ln^2\frac{\bar{\Lambda}}{2}\right.\\
    &\left.\hspace{1.5cm}+\left(-\frac{11552}{27}-\frac{128}{3}\kappa_\text{IR}+64\pi^2-\frac{2816}{9}\ln2\right)\ln\frac{\bar{\Lambda}}{2}-290.3(17) \right] + O(\varepsilon), \\
    p^\text{R}_{430}&= \frac{1}{(4\pi)^8} \left[ \frac{2}{9\varepsilon}\left( 96\ln\frac{\bar{\Lambda}}{2}-60+7\pi^2 \right)+\frac{1280}{9}\ln^2\frac{\bar{\Lambda}}{2} \right.\\
    &\left. \hspace{1.5cm}+ \left( -\frac{4256}{27}+\frac{80}{3}\pi^2+\frac{512}{9}\ln2 \right)\ln\frac{\bar{\Lambda}}{2} + 14.35(27)\right] + O(\varepsilon),
\end{split}
\end{equation}
where $\kappa_\text{IR}=1.0655(20)$. Together with Eq.~\eqref{eq:p421R}, these expressions constitute the main result of our paper. All divergences and logarithms match those predicted in Ref.~\cite{Gorda:2023mkk} by requiring finiteness and renormalization-group invariance of the physical pressure at N3LO.

\section{Missing N3LO constant}
\label{sec:c0}

\begin{figure}[!thbp]
    \centering
    \includegraphics[width=\textwidth]{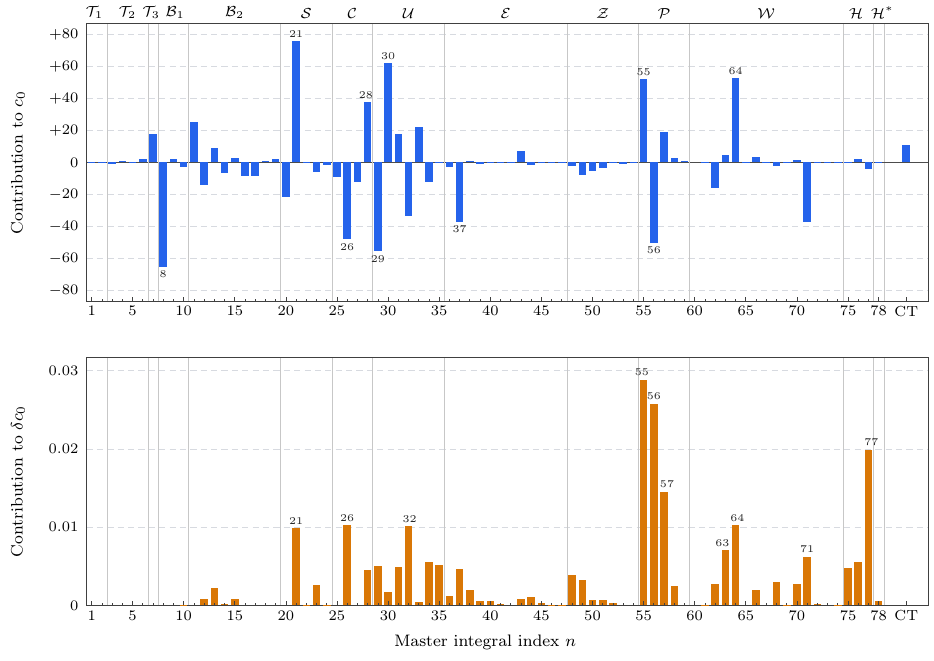}
    \caption{Contributions to $c_0$ and their numerical uncertainties at $N_c=N_f=3$. For each master, the upper panel shows the $\varepsilon^0$ coefficient of its contribution to $c_0$ after summing over color sectors. Bars 75--78 show the localized parts $\dot{\mathcal{I}}_j^{\mathrm{loc}}$ defined in Appendix~\ref{app:masterdecompositions}. The remaining terms $\dot{\mathcal{I}}_j^{\mathrm{cont}}$ contribute to the corresponding bars for masters 1--74. The final bar (CT) combines the two- and three-loop coupling UV counterterms. Together the upper-panel bars sum to $c_0$. The lower panel shows the standard error of each contribution.}
    \label{fig:c0_contributions}
\end{figure}

Combining the renormalized four-loop color sectors of Section~\ref{sec:renormalization} determines the last missing coefficient required to complete the weak-coupling expansion of cold and dense QCD to N3LO. In the normalization of Ref.~\cite{Gorda:2023mkk}, this coefficient is denoted by $c_0$ and corresponds to the constant part of the renormalized hard $O(\alpha_s^3)$ pressure after factoring out the dimensionally regulated screening-mass prefactor. From our results in Section~\ref{sec:renormalization}, we obtain
\begin{equation}
\label{eq:c0general}
    c_0=0.011(4)\, N_f-5.58(4)\, \frac{C_F^2}{N_f}+ 15.25(5)\,\frac{C_A C_F}{N_f}-18.272(15)\, \frac{C_A^2}{N_f}-3.17(5)\, C_F +0.384(27)\,C_A.
\end{equation}
The leading-$N_f$ coefficient $0.011(4)$, coming from the $N_f^3$ sector $p_{430}^{\text{R}}$, agrees within $1\sigma$ with the high-precision value $0.014032$ known from the large-$N_f$ limit~\cite{Gorda:2022zyc}.

Setting $N_c=N_f=3$ for three-flavor quark matter yields
\begin{equation}
\label{eq:c0qcd}
    c_0 = -40.84(5),
\end{equation}
corresponding to a relative numerical uncertainty of $0.13\%$, propagated directly from the independent master-integral evaluations as described in Section~\ref{sec:checks}.

Combining Eq.~\eqref{eq:c0qcd} with the previously known lower-order~\cite{Freedman:1976ub}, soft~\cite{Gorda:2018gpy,Gorda:2021znl,Gorda:2021kme}, and mixed~\cite{Gorda:2023mkk} contributions completes the N3LO pressure of cold and dense, beta-equilibrated unpaired quark matter with three massless quarks. Restoring the quark chemical potential $\mu=\mu_{\text{B}}/3$, the pressure normalized to the free-gas value $p_{\text{free}}=3\mu^4/(4\pi^2)$ reads~\cite{Gorda:2023mkk}
\begin{align}
\label{eq:poverpfree}
    \frac{p}{p_{\text{free}}} &\simeq 1 - 2\left(\frac{\alpha_s}{\pi}\right) - 3\left(\frac{\alpha_s}{\pi}\right)^2\left[\ln\!\left(3\frac{\alpha_s}{\pi}\right) + 3\ln X + 5.002070\right] \notag \\
    &\quad + 9\left(\frac{\alpha_s}{\pi}\right)^3\bigg[\frac{11}{12}\ln^2\!\left(3\frac{\alpha_s}{\pi}\right) - \bigl(6.5968(12) + 3\ln X\bigr)\ln\!\left(3\frac{\alpha_s}{\pi}\right) \notag \\
    &\qquad\qquad\qquad - \frac{9}{2}\ln^2 X - 18.283988\ln X - 22.09(4)\bigg],
\end{align}
where $\alpha_s=\alpha_s(\bar{\Lambda})$ is the $\overline{\text{MS}}$ strong coupling at the renormalization scale $\bar{\Lambda}$, $X \equiv \bar{\Lambda}/(2\mu) = 3\bar{\Lambda}/(2\mu_{\text{B}})$, and the constant term $-22.09(4)$ combines the soft and mixed contribution $5.1342(48)$~\cite{Gorda:2023mkk} with $\frac{2}{3}c_0$ from Eq.~\eqref{eq:c0qcd}. The decimal numbers without quoted uncertainties in Eq.~\eqref{eq:poverpfree} are rounded to six decimal places.

Figure~\ref{fig:c0_contributions} breaks down the $N_c=N_f=3$ result into the contributions of individual master integrals and lower-loop coupling counterterms, while Appendix~\ref{app:c0sectors} shows the corresponding decomposition separately for each color sector. Two features stand out in the upper panel. First, individual master contributions remain at the same order of magnitude as the final result $c_0=-40.84(5)$, spanning roughly $-65$ to $+75$, so assembling $c_0$ involves only modest cancellations rather than cancellations across orders of magnitude. Stronger cancellations occur within the smaller individual color sectors (Appendix~\ref{app:c0sectors}), especially $N_f^2 C_A$ and $N_f^3$, where $O(10\text{--}10^2)$ master contributions combine into much smaller sector totals. Second, after the numerator decompositions of Appendix~\ref{app:masterdecompositions}, the localized nine-propagator contributions $\dot{\mathcal{I}}_{75}^{\mathrm{loc}}$--$\dot{\mathcal{I}}_{78}^{\mathrm{loc}}$ enter with comparatively small weights and give only a minor direct contribution to the central value. The lower panel shows the corresponding statistical error budget: no single integral dominates the final uncertainty, with the largest individual contributions coming from the eight-propagator $\mathcal{P}$ masters ($\dot{\mathcal{I}}_{55}$, $\dot{\mathcal{I}}_{56}$, and $\dot{\mathcal{I}}_{57}$) and the localized nine-propagator contribution $\dot{\mathcal{I}}_{77}^{\mathrm{loc}}$.

\section{Discussion}
\label{sec:discussion}

In this paper, we have evaluated all four-loop vacuum diagrams contributing
to the pressure of $\mathrm{SU}(N_c)$ gauge theory with $N_f$ massless quark
flavors at zero temperature and equal nonzero quark chemical potentials.
Our main result, Eqs.~\eqref{eq:c0general} and~\eqref{eq:c0qcd}, fixes the remaining unknown part of the
non-logarithmic $O(\alpha_s^3)$ coefficient of the pressure for general
$N_c$ and $N_f$, reaching $0.1\%$ numerical precision for $N_c=N_f=3$. Its reliability rests on several independent checks:
agreement between two separate reductions to master integrals,
cross-checks of many master integrals using different evaluation methods,
cancellation of the gauge parameter, and cancellation of all ultraviolet
and infrared divergences.

For $N_c=N_f=3$, combining this result with the known soft and mixed
contributions completes the N3LO pressure of cold and dense unpaired
quark matter, providing the first complete new perturbative order for
this quantity in nearly 50 years. This result builds on a series of
earlier works addressing two complementary challenges:
the effective-theory treatment of infrared-divergent
contributions~\cite{Gorda:2018gpy,Gorda:2021znl,Gorda:2021kme,Gorda:2023mkk}
and the development of methods for reducing and evaluating multi-loop
integrals at finite
density~\cite{Ghisoiu:2016swa, Navarrete:2024ruu,Navarrete:2024zgz,Karkkainen:2025nkz}.

To evaluate the most demanding master integrals, we used dense LTD,
which adapts numerical techniques developed for multi-loop amplitudes
in vacuum to finite-density calculations. Together with its
finite-temperature extension~\cite{Seppanen:2025owq,Capatti:inprep}, this method has played a central
role in resolving three long-standing problems: the N3LO pressure
of the cold and dense electron gas~\cite{Karkkainen:2026yak}, the complete $O(g^6)$
pressure of hot Yang--Mills theory~\cite{Kajantie:2026hgd}, and the N3LO pressure
of cold and dense quark matter considered here. In each case, the missing piece
was the hard contribution from four-loop vacuum diagrams, which involved
master integrals that have so far resisted systematic analytic or semi-analytic evaluation.
Combining numerical LTD calculations with analytic techniques has made
these contributions accessible and provides a basis for extending
thermodynamic calculations to still higher orders.

Finally, with the N3LO pressure complete, the convergence and
renormalization-scale dependence of the weak-coupling expansion of dense
QCD can now be assessed at this order. This analysis is presented in our
companion Letter~\cite{companion}, while the use of the resulting pressure to
constrain the equation of state of neutron-star matter is left for future work.

\acknowledgments

We thank Samuel Abreu, Zeno Capatti, Maximilian Delto, Tyler Gorda, Valentin Hirschi, Lucien Huber, Keijo Kajantie, Aleksi Kurkela, Guy Moore, Juuso Österman, Saga Säppi, and Aleksi Vuorinen for useful discussions. 
This work was supported by the Research Council of Finland under projects 354533 and 347499 as well as the Centre of Excellence in Neutron-Star Physics, project 374062; and the European Research Council projects ExPertQCD, grant no.~101231521 and StellarQCD, grant no.~101268022. Y.S.\ acknowledges support from ANID under FONDECYT project No.\ 1231056 and Exploraci\'on Project No.\ 13250014. Computational resources have been provided by CSC - IT Center for Science, Finland. All Feynman diagrams have been prepared with Axodraw \cite{Collins:2016aya}. During the final cross-checks of our result, we learned that another collaboration had obtained a value of $c_0$ consistent with ours in a fully independent calculation using different methods. We subsequently coordinated the simultaneous release of the papers.

\emph{AI statement.}---%
OpenAI tools were used for stylistic editing and to improve the presentation and discussion of the results. No AI tools were used to perform the calculations.

\appendix
\section{Bare hard pressure at two and three loops}
\label{app:p2p3}

Here we give the two- and three-loop hard contributions $p_2$ and $p_3$ of Eq.~\eqref{eq:phardbare} in canonical
form. While $p_2$ is very simple, to compare $p_3$ with earlier results for dense QCD, we translate between the dotted and
undotted bases. Using the procedure outlined in Section~\ref{sec:algorithm}, the coefficients for $p_2$ and $p_3$ as in Eq.~\eqref{eq:pL} read
\begin{equation}
\begin{split}
\label{eq:p2p3}
p_{210}&= -\frac{1}{2}(d-1)\;\dot{\mathcal{I}}(1_+,1_+,0), \\
p_{310} &= -\frac{1}{4}(d-1)(d-3)\;\dot{\mathcal{I}}(1_+,1_+,0_+,0,1,1)+\frac{1}{8}(d-1)(d-7)\;\dot{\mathcal{I}}(1_+,1_+,0,0,1,1) \\
&-4(d-1)\;\dot{\mathcal{I}}(2,1_+,1,1,1,-2)+(d-1)\;\dot{\mathcal{I}}(1,1_+,1_+,1,1,-1),\\
p_{311} &= -\frac{1}{2}(d-1)^2\;\dot{\mathcal{I}}(2_+,1_+,1_+,0,0,0) + (d-1)(d-3)\;\dot{\mathcal{I}}(1_+,1_+,1_+,1,0,0) \\
&-(d-1)\;\dot{\mathcal{I}}(1_+,1_+,0_+,0,1,1) -\frac{1}{4}(d-1)(d-7)\;\dot{\mathcal{I}}(1_+,1_+,0,0,1,1) \\
&+(d-1)^2\;\dot{\mathcal{I}}(1_+,1_+,1_+,1,1,-1) -2(d-1)\;\dot{\mathcal{I}}(1,1_+,1_+,1,1,-1), \\
p_{320}&=-(d-1) \;\dot{\mathcal{I}}(1_+,1_+,1_+,1,0,0) + \frac{1}{4}(d-1)\;\dot{\mathcal{I}}(1_+,1_+,0,0,1,1) \\
&-2\;\dot{\mathcal{I}}(1,1_+,1_+,1,1,-1) + 4\;\dot{\mathcal{I}}(2,1_+,1_+,1,1,-2).
\end{split}
\end{equation}
These results agree with those of, e.g., Ref.~\cite{Vuorinen:2003fs}, upon expanding numerators, taking the zero-temperature limit, and dropping scaleless tadpole integrals.

Collecting the $\varepsilon$-expansions for the relevant integrals from Appendix~\ref{app:resultsmasters}, the resulting expressions for the two- and three-loop contributions to $O(\varepsilon^2)$ and $O(\varepsilon)$, respectively, read
\begin{equation}
\begin{split}
\label{eq:p2p3epsilon}
    p_{210}&=\frac{2}{(4\pi)^4}\left( \frac{\bar{\Lambda}}{2} \right)^{4\varepsilon}\left[ -2-10\varepsilon+\varepsilon^2(-34+\pi^2) \right], \\
    p_{310}&= \frac{-44}{3(4\pi)^6}\left( \frac{\bar{\Lambda}}{2} \right)^{6\varepsilon}\left[ \frac{1}{\varepsilon}+\frac{307}{33}+(41.8385315858310\ldots)\varepsilon \right], \\
    p_{311}&= \frac{2}{3(4\pi)^6}\left( \frac{\bar{\Lambda}}{2} \right)^{6\varepsilon}\left[ 51+(299.4021774753\ldots)\varepsilon \right], \\
    p_{320}&= \frac{-16}{3(4\pi)^6}\left( \frac{\bar{\Lambda}}{2} \right)^{6\varepsilon}\left[ \frac{1}{\varepsilon} + \pi^2+4\ln 2-\frac{73}{12} +(21.119022658195\ldots)\varepsilon \right].
\end{split}
\end{equation}

\section{Four-loop master-integral coefficients}
\label{app:coeffs}

Tables~\ref{tab:c410}--\ref{tab:c430} list the coefficients $\dot{c}_{4ji,n}(d)$ in Eq.~\eqref{eq:p4dotted} for the dotted master integrals in Table~\ref{tab:fourloopcoefficients}. All unlisted coefficients vanish.

\begingroup
\footnotesize
\setlength{\tabcolsep}{3pt}
\medmuskip=1.5mu
\renewcommand{\arraystretch}{1.4}
\setlength{\LTcapwidth}{\textwidth}
\begin{longtable}{|r|c|r|c|r|c|r|c|}
\hline
$n$ & $\dot{c}_{410,n}(d)$ & $n$ & $\dot{c}_{410,n}(d)$ & $n$ & $\dot{c}_{410,n}(d)$ & $n$ & $\dot{c}_{410,n}(d)$ \\
\hline\hline
\endfirsthead
\multicolumn{8}{c}{Table~\thetable\ (continued)} \\[1pt]
\hline
$n$ & $\dot{c}_{410,n}(d)$ & $n$ & $\dot{c}_{410,n}(d)$ & $n$ & $\dot{c}_{410,n}(d)$ & $n$ & $\dot{c}_{410,n}(d)$ \\
\hline\hline
\endhead
\hline
\multicolumn{8}{r}{Continued on next page} \\
\endfoot
\hline
\caption{Nonzero coefficients $\dot{c}_{410,n}(d)$ of the $N_f C_A^2$ sector $p_{410}$.}\label{tab:c410}
\endlastfoot
7 & $- \frac{d^{3} - 15 d^{2} + 51 d - 69}{8}$ & 29 & $\frac{(d - 1) (7 d + 1)}{2 d}$ & 47 & $- \frac{(d - 1)^{2}}{4}$ & 66 & $2 (d - 1)^{2}$ \\[1pt]
8 & $- \frac{2 (d - 1)}{3 (d - 2)}$ & 31 & $- \frac{(d - 1)^{2}}{2}$ & 48 & $- 2 (d - 1)$ & 67 & $\frac{(d - 3) (3 d - 11)}{4}$ \\[1pt]
11 & $\frac{d^{3} - 15 d^{2} + 55 d - 73}{4}$ & 36 & $\frac{d^{3} - 23 d^{2} + 87 d - 129}{4}$ & 49 & $\frac{4 (d - 1) (d + 1)}{3 d}$ & 68 & $- \frac{(d - 1)^{2}}{2}$ \\[1pt]
16 & $\frac{d^{3} - 15 d^{2} + 55 d - 73}{8}$ & 37 & $- \frac{d^{2} + 12 d - 29}{2}$ & 50 & $\frac{d^{3} - 13 d^{2} + 51 d - 71}{4}$ & 69 & $- \frac{(d - 1)^{2}}{2}$ \\[1pt]
20 & $\frac{\substack{45 d^{5} - 349 d^{4} + 731 d^{3}\\{}- 137 d^{2} - 176 d - 18}}{48 d^{2} (d - 3)}$ & 38 & $\frac{(d - 1)^{2}}{2}$ & 51 & $\frac{3 (d^{3} - 14 d^{2} + 53 d - 64)}{4}$ & 70 & $4$ \\[1pt]
21 & $\frac{d^{4} - 16 d^{3} + 76 d^{2} - 108 d + 7}{8 d}$ & 39 & $- \frac{d^{3} - 13 d^{2} + 51 d - 71}{4}$ & 52 & $- \frac{2 d^{3} - 29 d^{2} + 108 d - 145}{4}$ & 71 & $- 2 (d - 1)$ \\[1pt]
22 & $- \frac{(d - 3) (d^{2} - 10 d + 17)}{8}$ & 40 & $\frac{d^{3} - 13 d^{2} + 51 d - 71}{4}$ & 53 & $\frac{(d - 3) (3 d - 11)}{8}$ & 72 & $- \frac{d^{3} - 13 d^{2} + 51 d - 71}{2}$ \\[1pt]
23 & $- \frac{9 d^{2} - 4 d - 21}{12}$ & 41 & $\frac{d^{4} - 18 d^{3} + 67 d^{2} - 84 d + 2}{2 d}$ & 60 & $\frac{d^{3} - 15 d^{2} + 55 d - 73}{2}$ & 74 & $\frac{d^{3} - 13 d^{2} + 51 d - 71}{2}$ \\[1pt]
24 & $\frac{d^{3} - 15 d^{2} + 55 d - 81}{6}$ & 42 & $\frac{9 d^{3} - 76 d^{2} + 99 d + 16}{12 d}$ & 61 & $-8$ & 76 & $- \frac{16 (d - 1)}{3}$ \\[1pt]
25 & $- \frac{\substack{195 d^{5} - 754 d^{4} - 680 d^{3}\\{}+ 5834 d^{2} - 6619 d + 1064}}{48 d (d - 3)^{2}}$ & 43 & $- d^{2} + 8 d - 9$ & 62 & $- 4 (d - 1)$ & 78 & $- \frac{d^{3} - 15 d^{2} + 55 d - 73}{24}$ \\[1pt]
26 & $\frac{d^{3} - 13 d^{2} + 47 d - 63}{4}$ & 44 & $- \frac{(d - 9) (d - 1)}{4}$ & 63 & $(d - 1)^{2}$ &  &  \\[1pt]
27 & $- \frac{6 d^{4} - 147 d^{3} + 566 d^{2} - 681 d + 16}{48 d}$ & 45 & $- \frac{d^{3} - 14 d^{2} + 53 d - 48}{4}$ & 64 & $8 (d - 1)$ &  &  \\[1pt]
28 & $- \frac{3 d^{3} - 53 d^{2} + 205 d - 275}{8}$ & 46 & $- \frac{(d - 1)^{2}}{2}$ & 65 & $- (d - 3) (3 d - 11)$ &  &  \\[1pt]
\end{longtable}

\begin{longtable}{|r|c|r|c|r|c|r|c|}
\hline
$n$ & $\dot{c}_{411,n}(d)$ & $n$ & $\dot{c}_{411,n}(d)$ & $n$ & $\dot{c}_{411,n}(d)$ & $n$ & $\dot{c}_{411,n}(d)$ \\
\hline\hline
\endfirsthead
\multicolumn{8}{c}{Table~\thetable\ (continued)} \\[1pt]
\hline
$n$ & $\dot{c}_{411,n}(d)$ & $n$ & $\dot{c}_{411,n}(d)$ & $n$ & $\dot{c}_{411,n}(d)$ & $n$ & $\dot{c}_{411,n}(d)$ \\
\hline\hline
\endhead
\hline
\multicolumn{8}{r}{Continued on next page} \\
\endfoot
\hline
\caption{Nonzero coefficients $\dot{c}_{411,n}(d)$ of the $N_f C_A C_F$ sector $p_{411}$.}\label{tab:c411}
\endlastfoot
4 & $(d - 1)^{2}$ & 25 & $\frac{(3 d - 5) (2 d^{3} + 5 d^{2} - 26 d + 3)}{2 d (d - 3)}$ & 43 & $4 (d^{2} - 8 d + 9)$ & 61 & $24$ \\[1pt]
7 & $\frac{5 d^{3} - 69 d^{2} + 235 d - 315}{8}$ & 26 & $- d^{3} + 12 d^{2} - 40 d + 53$ & 44 & $(d - 9) (d - 1)$ & 62 & $12 (d - 1)$ \\[1pt]
8 & $\frac{(d - 1) (d + 1)^{2}}{d (d - 2)}$ & 27 & $\frac{3 d^{4} - 77 d^{3} + 337 d^{2} - 443 d + 20}{8 d}$ & 45 & $\frac{3 d^{3} - 45 d^{2} + 165 d - 139}{4}$ & 65 & $2 (d - 3) (3 d - 11)$ \\[1pt]
9 & $- \frac{(d - 1)^{4}}{2 d}$ & 28 & $\frac{3 d^{3} - 97 d^{2} + 413 d - 607}{8}$ & 46 & $2 (d - 1)^{2}$ & 66 & $- 4 (d - 1)^{2}$ \\[1pt]
10 & $\frac{(d - 7) (d - 1)^{2}}{2}$ & 29 & $- \frac{(d - 1) (7 d + 1)}{d}$ & 47 & $(d - 1)^{2}$ & 69 & $2 (d - 1)^{2}$ \\[1pt]
11 & $- \frac{3 d^{3} - 45 d^{2} + 173 d - 227}{4}$ & 31 & $2 (d - 1)^{2}$ & 48 & $4 (d - 1)$ & 70 & $-16$ \\[1pt]
14 & $4 (d - 1)^{2}$ & 36 & $- \frac{3 (d^{3} - 23 d^{2} + 87 d - 129)}{4}$ & 49 & $- \frac{2 (d - 1)^{2} (4 d + 1)}{d}$ & 71 & $8 (d - 1)$ \\[1pt]
16 & $- \frac{d^{3} - 13 d^{2} + 51 d - 71}{2}$ & 37 & $- d^{2} + 8 d - 23$ & 50 & $\frac{d^{3} + 9 d^{2} - 105 d + 191}{4}$ & 72 & $\frac{3 d^{3} - 41 d^{2} + 157 d - 215}{2}$ \\[1pt]
21 & $- \frac{d^{4} - 18 d^{3} + 96 d^{2} - 126 d + 7}{4 d}$ & 38 & $- 2 (d - 1)^{2}$ & 51 & $\begin{gathered}- 2 d^{3} + 26 d^{2}\\{}- 94 d + 114\end{gathered}$ & 73 & $\frac{(d - 3) (d^{2} - 8 d + 23)}{2}$ \\[1pt]
22 & $\frac{(d - 3) (d^{2} - 10 d + 17)}{2}$ & 39 & $d^{3} - 10 d^{2} + 31 d - 38$ & 52 & $\frac{3 d^{3} - 41 d^{2} + 157 d - 215}{2}$ & 74 & $- \frac{3 d^{3} - 37 d^{2} + 149 d - 211}{2}$ \\[1pt]
23 & $\frac{(d + 7) (d^{2} + 2 d - 7)}{8}$ & 40 & $- \frac{d^{3} - 43 d^{2} + 223 d - 341}{4}$ & 53 & $- (d - 3) (d - 1)^{2}$ & 78 & $\frac{d^{3} - 15 d^{2} + 55 d - 73}{8}$ \\[1pt]
24 & $- \frac{d^{3} - 15 d^{2} + 55 d - 81}{2}$ & 41 & $- \frac{d^{4} - 20 d^{3} + 75 d^{2} - 90 d + 2}{d}$ & 60 & $- \frac{3 (d^{3} - 15 d^{2} + 55 d - 73)}{2}$ &  &  \\[1pt]
\end{longtable}

\begin{longtable}{|r|c|r|c|r|c|r|c|}
\hline
$n$ & $\dot{c}_{412,n}(d)$ & $n$ & $\dot{c}_{412,n}(d)$ & $n$ & $\dot{c}_{412,n}(d)$ & $n$ & $\dot{c}_{412,n}(d)$ \\
\hline\hline
\endfirsthead
\multicolumn{8}{c}{Table~\thetable\ (continued)} \\[1pt]
\hline
$n$ & $\dot{c}_{412,n}(d)$ & $n$ & $\dot{c}_{412,n}(d)$ & $n$ & $\dot{c}_{412,n}(d)$ & $n$ & $\dot{c}_{412,n}(d)$ \\
\hline\hline
\endhead
\hline
\multicolumn{8}{r}{Continued on next page} \\
\endfoot
\hline
\caption{Nonzero coefficients $\dot{c}_{412,n}(d)$ of the $N_f C_F^2$ sector $p_{412}$.}\label{tab:c412}
\endlastfoot
1 & $- \frac{(d - 1)^{3}}{2}$ & 19 & $2 (d - 1)^{3}$ & 39 & $- (d - 5) (d - 1)^{2}$ & 54 & $(d - 3) (d - 1)^{2}$ \\[1pt]
2 & $- \frac{(d - 1)^{3}}{3}$ & 21 & $- (d - 9) (d - 1)$ & 40 & $- \frac{d^{3} + 17 d^{2} - 121 d + 199}{2}$ & 60 & $d^{3} - 15 d^{2} + 55 d - 73$ \\[1pt]
4 & $(d - 5) (d - 1)^{2}$ & 22 & $- \frac{(d - 3) (d^{2} - 10 d + 17)}{2}$ & 41 & $- 4 (d - 3) (d - 1)$ & 61 & $-16$ \\[1pt]
6 & $2 (d - 3) (d - 1)^{2}$ & 23 & $\frac{d^{3} - 15 d^{2} - 81 d + 255}{12}$ & 43 & $- 4 (d^{2} - 8 d + 9)$ & 62 & $- 8 (d - 1)$ \\[1pt]
7 & $- \frac{5 d^{3} - 59 d^{2} + 203 d - 261}{4}$ & 24 & $\frac{d^{3} - 15 d^{2} + 55 d - 81}{3}$ & 44 & $- (d - 9) (d - 1)$ & 69 & $- 2 (d - 1)^{2}$ \\[1pt]
9 & $- 2 (d - 1)^{2}$ & 26 & $d^{3} - 11 d^{2} + 33 d - 43$ & 45 & $- \frac{(d - 1) (d^{2} - 16 d + 43)}{2}$ & 70 & $16$ \\[1pt]
10 & $- (d - 7) (d - 1)^{2}$ & 27 & $\frac{3 d^{3} - 9 d^{2} + 5 d - 31}{4}$ & 46 & $- 2 (d - 1)^{2}$ & 71 & $- 8 (d - 1)$ \\[1pt]
11 & $\frac{(d - 9) (d - 3)^{2}}{2}$ & 28 & $\frac{3 (d^{3} - 3 d^{2} - d + 19)}{4}$ & 47 & $- (d - 1)^{2}$ & 72 & $- d^{3} + 15 d^{2} - 55 d + 73$ \\[1pt]
14 & $- 8 (d - 1)^{2}$ & 31 & $- 2 (d - 1)^{2}$ & 50 & $- \frac{3 d^{3} - 17 d^{2} - 3 d + 49}{2}$ & 73 & $- (d - 3) (d^{2} - 8 d + 23)$ \\[1pt]
16 & $- \frac{3 d^{3} - 19 d^{2} + 17 d + 31}{2}$ & 35 & $- (d - 9) (d - 1)^{2}$ & 51 & $d^{3} - 10 d^{2} + 29 d - 36$ & 74 & $(d - 3) (d^{2} - 8 d + 23)$ \\[1pt]
18 & $(d - 1)^{3}$ & 36 & $\frac{d^{3} - 23 d^{2} + 87 d - 129}{2}$ & 52 & $- (d - 5) (d^{2} - 7 d + 14)$ & 78 & $- \frac{d^{3} - 15 d^{2} + 55 d - 73}{12}$ \\[1pt]
\end{longtable}

\begin{longtable}{|r|c|r|c|r|c|r|c|}
\hline
$n$ & $\dot{c}_{420,n}(d)$ & $n$ & $\dot{c}_{420,n}(d)$ & $n$ & $\dot{c}_{420,n}(d)$ & $n$ & $\dot{c}_{420,n}(d)$ \\
\hline\hline
\endfirsthead
\multicolumn{8}{c}{Table~\thetable\ (continued)} \\[1pt]
\hline
$n$ & $\dot{c}_{420,n}(d)$ & $n$ & $\dot{c}_{420,n}(d)$ & $n$ & $\dot{c}_{420,n}(d)$ & $n$ & $\dot{c}_{420,n}(d)$ \\
\hline\hline
\endhead
\hline
\multicolumn{8}{r}{Continued on next page} \\
\endfoot
\hline
\caption{Nonzero coefficients $\dot{c}_{420,n}(d)$ of the $N_f^2 C_A$ sector $p_{420}$.}\label{tab:c420}
\endlastfoot
7 & $- \frac{(d - 11) (d - 1)}{4}$ & 28 & $- \frac{27 d - 29}{24}$ & 46 & $- \frac{32}{3}$ & 58 & $4 (d - 1)$ \\[1pt]
8 & $- \frac{d^{4} - 5 d^{3} + 6 d^{2} - 11 d + 1}{d (d - 2)}$ & 29 & $- \frac{3 d^{2} - 13 d + 2}{d}$ & 47 & $- \frac{64}{3}$ & 59 & $- 4 (d - 3)$ \\[1pt]
11 & $\frac{3 d^{2} - 30 d + 31}{6}$ & 30 & $\frac{4 (7 d + 1)}{d}$ & 48 & $-12$ & 61 & $3 d - 5$ \\[1pt]
12 & $2 (d - 1)$ & 31 & $d - 1$ & 50 & $-8$ & 62 & $-8$ \\[1pt]
16 & $- \frac{3 d + 1}{3}$ & 33 & $- 4 (d - 1)$ & 51 & $\frac{15 d + 23}{4}$ & 70 & $- \frac{3 d - 5}{2}$ \\[1pt]
21 & $\frac{9 d^{2} - 25 d - 2}{8 d}$ & 36 & $- d - 1$ & 52 & $16$ & 71 & $4$ \\[1pt]
22 & $- \frac{3 d^{2} - 21 d + 28}{12}$ & 43 & $- \frac{5 d - 3}{4}$ & 55 & $16$ & 75 & $\frac{32}{3}$ \\[1pt]
24 & $\frac{3 d - 5}{6}$ & 44 & $-4$ & 56 & $- 4 (d - 1)$ & 77 & $- \frac{16}{3}$ \\[1pt]
26 & $\frac{12 d^{2} - 105 d + 403}{24}$ & 45 & $\frac{3 d - 149}{12}$ & 57 & $\frac{4 (3 d - 7)}{3}$ &  &  \\[1pt]
\end{longtable}

\begin{longtable}{|r|c|r|c|r|c|r|c|}
\hline
$n$ & $\dot{c}_{421,n}(d)$ & $n$ & $\dot{c}_{421,n}(d)$ & $n$ & $\dot{c}_{421,n}(d)$ & $n$ & $\dot{c}_{421,n}(d)$ \\
\hline\hline
\endfirsthead
\multicolumn{8}{c}{Table~\thetable\ (continued)} \\[1pt]
\hline
$n$ & $\dot{c}_{421,n}(d)$ & $n$ & $\dot{c}_{421,n}(d)$ & $n$ & $\dot{c}_{421,n}(d)$ & $n$ & $\dot{c}_{421,n}(d)$ \\
\hline\hline
\endhead
\hline
\multicolumn{8}{r}{Continued on next page} \\
\endfoot
\hline
\caption{Nonzero coefficients $\dot{c}_{421,n}(d)$ of the $N_f^2 C_F$ sector $p_{421}$.}\label{tab:c421}
\endlastfoot
3 & $2 (d - 5) (d - 1)$ & 15 & $16 (d - 1)$ & 33 & $8 (d - 1)$ & 52 & $- \frac{128}{3}$ \\[1pt]
4 & $- (d - 1)^{2}$ & 16 & $2 (d - 3)^{2}$ & 36 & $2 (d + 1)$ & 58 & $- 8 (d - 1)$ \\[1pt]
5 & $8 (d - 1)$ & 17 & $4 (d - 1)^{2}$ & 43 & $3 d - 1$ & 59 & $8 (d - 3)$ \\[1pt]
6 & $- 2 (d - 1)^{2}$ & 21 & $- 2 (d - 9)$ & 44 & $8$ & 61 & $- 2 (3 d - 5)$ \\[1pt]
7 & $\frac{6 d^{2} - 51 d + 55}{6}$ & 22 & $\frac{3 d^{2} - 18 d + 23}{6}$ & 45 & $\frac{2 (3 d + 35)}{3}$ & 62 & $16$ \\[1pt]
8 & $- 4 (d - 1)$ & 24 & $- \frac{3 d - 5}{3}$ & 46 & $\frac{64}{3}$ & 70 & $2 (3 d - 5)$ \\[1pt]
10 & $(d - 1)^{2}$ & 26 & $- \frac{2 d^{2} - 17 d + 69}{2}$ & 47 & $\frac{128}{3}$ & 71 & $-16$ \\[1pt]
11 & $- d^{2} + 14 d - 17$ & 28 & $- \frac{6 d^{2} - 45 d + 37}{6}$ & 48 & $32$ & 75 & $- \frac{64}{3}$ \\[1pt]
12 & $- 12 (d - 1)$ & 29 & $8 (d - 9)$ & 50 & $\frac{2 (3 d^{2} - 12 d + 41)}{3}$ & 77 & $\frac{64}{3}$ \\[1pt]
14 & $- 8 (d - 1)$ & 31 & $- 2 (d - 1)$ & 51 & $- \frac{2 (15 d + 23)}{3}$ &  &  \\[1pt]
\end{longtable}

\begin{longtable}{|r|c|r|c|r|c|}
\hline
$n$ & $\dot{c}_{430,n}(d)$ & $n$ & $\dot{c}_{430,n}(d)$ & $n$ & $\dot{c}_{430,n}(d)$ \\
\hline\hline
\endfirsthead
\multicolumn{6}{c}{Table~\thetable\ (continued)} \\[1pt]
\hline
$n$ & $\dot{c}_{430,n}(d)$ & $n$ & $\dot{c}_{430,n}(d)$ & $n$ & $\dot{c}_{430,n}(d)$ \\
\hline\hline
\endhead
\hline
\multicolumn{6}{r}{Continued on next page} \\
\endfoot
\hline
\caption{Nonzero coefficients $\dot{c}_{430,n}(d)$ of the $N_f^3$ sector $p_{430}$.}\label{tab:c430}
\endlastfoot
3 & $- 2 (d - 3)$ & 13 & $16$ & 32 & $-8$ \\[1pt]
11 & $d - 1$ & 22 & $- \frac{d - 1}{6}$ & 33 & $8$ \\[1pt]
12 & $-4$ & 31 & $2$ & 34 & $- \frac{32}{3}$ \\[1pt]
\end{longtable}
\endgroup

\section{Results for the master integrals}
\label{app:resultsmasters}

Tables~\ref{tab:twoloopcoefficients}, \ref{tab:threeloopcoefficients}, and \ref{tab:fourloopcoefficients} collect the $\varepsilon$-expansion coefficients of the two-, three-, and four-loop master integrals needed for the pressure up to $O(g^6)$. The expansions are given up to and including $O(\varepsilon^2)$, $O(\varepsilon)$, and $O(\varepsilon^0)$, respectively. At each loop order, a common normalization factor is omitted as specified in the corresponding caption.

Each integral is identified by its list representation. In the four-loop table, $n$ indexes the dotted-basis masters $\dot{\mathcal{I}}_n$ of Eq.~\eqref{eq:p4dotted}, and the topology labels refer to Fig.~\ref{fig:4loopmastersector}. Numerical uncertainties are given in parentheses in units of the last displayed decimal place.

The two-loop master, three-loop rows~1 and~2, and four-loop rows~1--7 factorize into tadpoles, sunsets, or both~\cite{Osterman:2023tnt}. In three-loop rows~3, 7, 10, and~11, integrating a vacuum bubble leaves a finite-density sunset with a noninteger bosonic propagator power~\cite{Osterman:2025thesis}. In four-loop row~8, the tadpole multiplies the three-loop basketball of Appendix~E of Ref.~\cite{Osterman:2025thesis} with one squared bosonic propagator. Treating the squared fermionic propagator in row~9 as a mass derivative~\cite{Ghisoiu:2016swa} gives $\dot{\mathcal{I}}_9=(6\varepsilon-1)\dot{\mathcal{I}}_8/(2-3\varepsilon)$. Rows~20 and~25 are the integrals $I_{\mathcal{S}}$ and $I_{\mathcal{C}}$ of Ref.~\cite{Karkkainen:2025nkz}, respectively.

\begingroup
\scriptsize
\setlength{\tabcolsep}{2.5pt}
\renewcommand{\arraystretch}{1.35}
\setlength{\LTcapwidth}{\textwidth}
\begin{longtable}{|c|c|c|c|}
\hline
List representation & $\varepsilon^0$ & $\varepsilon^1$ & $\varepsilon^2$ \\
\hline\hline
$(1_+,1_+,0)$ & $4$ & $24$ & $92-2\pi^2$ \\[1pt]
\hline
\caption{Coefficients of the two-loop master-integral $\varepsilon$-expansion, with the common factor $(4\pi)^{-4}(\bar\Lambda/2)^{4\varepsilon}$ omitted.}\label{tab:twoloopcoefficients}
\end{longtable}
\endgroup

\begingroup
\scriptsize
\setlength{\tabcolsep}{2.5pt}
\renewcommand{\arraystretch}{1.35}
\setlength{\LTcapwidth}{\textwidth}
\begin{longtable}{|c|c|c|c|c|}
\hline
List representation & $\varepsilon^{-2}$ & $\varepsilon^{-1}$ & $\varepsilon^0$ & $\varepsilon^1$ \\
\hline\hline
\endfirsthead
\multicolumn{5}{c}{Table~\thetable\ (continued)} \\[1pt]
\hline
List representation & $\varepsilon^{-2}$ & $\varepsilon^{-1}$ & $\varepsilon^0$ & $\varepsilon^1$ \\
\hline\hline
\endhead
\hline
\multicolumn{5}{r}{Continued on next page} \\
\endfoot
\hline
\caption{Coefficients of the three-loop master-integral $\varepsilon$-expansions, with the common factor $(4\pi)^{-6}(\bar\Lambda/2)^{6\varepsilon}$ omitted.}\label{tab:threeloopcoefficients}
\endlastfoot
$(1_+,1_+,1_+,1,0,0)$ & $0$ & $8$ & $72$ & $392-6\pi^2$ \\[1pt]
$(2_+,1_+,1_+,0,0,0)$ & $0$ & $4$ & $24$ & $92-3\pi^2$ \\[1pt]
$(1_+,1_+,0_+,0,1,1)$ & $0$ & $4$ & $40$ & $243-3\pi^2$ \\[1pt]
$(1_+,1_+,0,0,1,1)$ & $0$ & $24$ & $\frac{8}{3}(91-16\ln 2)$ & $\frac{4462}{3}-\frac{170\pi^2}{9}-\frac{1472\ln 2}{3}+\frac{128\ln^2 2}{3}$ \\[1pt]
$(1_+,1_+,1_+,1,1,0)$ & $-4$ & $-38$ & $-228+3\pi^2+8\zeta(3)$ & $-1106+\frac{57\pi^2}{2}+\frac{4\pi^4}{15}+92\zeta(3)$ \\[1pt]
$(1,1_+,1_+,1,1,0)$ & $-4$ & $-40$ & $-252+\frac{13\pi^2}{3}-32\ln 2+28\zeta(3)$ & $-703.52651125086\ldots$ \\[1pt]
$(1,1,1_+,1,1,0)$ & $-2$ & $-20$ & $-126+\frac{3\pi^2}{2}$ & $-640+15\pi^2+22\zeta(3)$ \\[1pt]
$(1_+,1_+,1_+,1,1,-1)$ & $0$ & $-2$ & $-\frac{39}{2}$ & $-\frac{233}{2}+\frac{3\pi^2}{2}+8\zeta(3)$ \\[1pt]
$(1,1_+,1_+,1,1,-1)$ & $0$ & $6$ & $\frac{2}{3}(95-32\ln 2)$ & $215.05370106981\ldots$ \\[1pt]
$(1,1,1_+,1,1,-1)$ & $0$ & $1$ & $10$ & $\frac{243}{4}-\frac{3\pi^2}{4}$ \\[1pt]
$(2,1_+,1,1,1,-2)$ & $0$ & $\frac{1}{3}$ & $\frac{61}{18}$ & $\frac{2251}{108}-\frac{\pi^2}{4}$ \\[1pt]
$(2,1_+,1_+,1,1,-2)$ & $0$ & $\frac{8}{3}$ & $\frac{400}{9}-\frac{4\pi^2}{3}-\frac{32\ln2}{3}$ & $113.733065771519\ldots$ \\[1pt]
\end{longtable}
\endgroup

\begingroup
\scriptsize
\setlength{\tabcolsep}{2.5pt}
\renewcommand{\arraystretch}{1.35}
\setlength{\LTcapwidth}{\textwidth}
\begin{longtable}{|r|c|c|c|c|c|}
\hline
$n$ & Topology & List representation & $\varepsilon^{-2}$ & $\varepsilon^{-1}$ & $\varepsilon^0$ \\
\hline\hline
\endfirsthead
\multicolumn{6}{c}{Table~\thetable\ (continued)} \\[1pt]
\hline
$n$ & Topology & List representation & $\varepsilon^{-2}$ & $\varepsilon^{-1}$ & $\varepsilon^0$ \\
\hline\hline
\endhead
\hline
\multicolumn{6}{r}{Continued on next page} \\
\endfoot
\hline
\caption{Coefficients of the four-loop master-integral $\varepsilon$-expansions, with the common factor $(4\pi)^{-8}(\bar\Lambda/2)^{8\varepsilon}$ omitted. The common IR-pole contribution in rows 75 and 77 is denoted by $\kappa_{\mathrm{IR}}=1.0655(20)$.}\label{tab:fourloopcoefficients}
\endlastfoot
1 & $\mathcal{T}_1$ & $(2_+,2_+,1_+,1_+,0,0,0,0,0,0)$ & $4$ & $24$ & $92-4 \pi^{2}$ \\[1pt]
2 & $\mathcal{T}_1$ & $(3_+,1_+,1_+,1_+,0,0,0,0,0,0)$ & $0$ & $0$ & $2$ \\[1pt]
3 & $\mathcal{T}_2$ & $(1_+,1_+,1_+,1_+,2,0,0,0,0,0)$ & $-2$ & $-14$ & $-64+2 \pi^{2}$ \\[1pt]
4 & $\mathcal{T}_2$ & $(1_+,2_+,1_+,1_+,1,0,0,0,0,0)$ & $8$ & $72$ & $392-8 \pi^{2}$ \\[1pt]
5 & $\mathcal{T}_2$ & $(1_+,2_+,1_+,1_+,2,0,0,-1,0,0)$ & $0$ & $-4$ & $-32$ \\[1pt]
6 & $\mathcal{T}_2$ & $(2_+,1_+,1_+,1_+,1,0,0,0,0,0)$ & $2$ & $14$ & $56-2 \pi^{2}$ \\[1pt]
7 & $\mathcal{T}_3$ & $(1_+,1_+,1_+,1_+,0,1,0,0,1,0)$ & $16$ & $192$ & $1344-16 \pi^{2}$ \\[1pt]
8 & $\mathcal{B}_1$ & $(1_+,1_+,2,1_+,0,0,0,0,0,1)$ & $-4$ & $-44$ & $-296+4 \pi^{2}$ \\[1pt]
9 & $\mathcal{B}_1$ & $(2_+,1_+,1,1_+,0,0,0,0,0,1)$ & $2$ & $13$ & $\frac{71}{2}-2 \pi^{2}$ \\[1pt]
10 & $\mathcal{B}_1$ & $(2_+,1_+,1_+,1_+,0,0,0,0,0,1)$ & $6$ & $41$ & $87.88332(30)$ \\[1pt]
11 & $\mathcal{B}_2$ & $(1_+,1_+,1_+,1,1,1,0,0,0,0)$ & $8$ & $104$ & $800-\tfrac{32}{3}\pi^2+64\ln 2-56\zeta(3)$ \\[1pt]
12 & $\mathcal{B}_2$ & $(1_+,1_+,1_+,2,1,1,0,-1,0,0)$ & $2$ & $\frac{2}{3}(15+2\pi^2)$ & $142.8494(16)$ \\[1pt]
13 & $\mathcal{B}_2$ & $(1_+,1_+,1_+,3,1,1,0,-2,0,0)$ & $\frac{1}{3}$ & $\frac{1}{3}(-5+2\pi^2)$ & $37.4917(30)$ \\[1pt]
14 & $\mathcal{B}_2$ & $(2_+,1_+,1_+,1,1,1,0,-1,0,0)$ & $\frac{3}{2}$ & $\frac{73}{4}$ & $117.1016(6)$ \\[1pt]
15 & $\mathcal{B}_2$ & $(2_+,1_+,1_+,2,1,1,0,-2,0,0)$ & $0$ & $\frac{1}{6}(-1+2\pi^2)$ & $28.8523(13)$ \\[1pt]
16 & $\mathcal{B}_2$ & $(1_+,1_+,1_+,1_+,1,1,0,0,0,0)$ & $8$ & $100$ & $740-8 \pi^{2}-16 \zeta(3)$ \\[1pt]
17 & $\mathcal{B}_2$ & $(1_+,1_+,1_+,1_+,2,1,0,-1,0,0)$ & $-2$ & $-28$ & $-214+2 \pi^{2}$ \\[1pt]
18 & $\mathcal{B}_2$ & $(1_+,1_+,1_+,2_+,1,1,0,-1,0,0)$ & $1$ & $18$ & $152-\pi^{2}$ \\[1pt]
19 & $\mathcal{B}_2$ & $(2_+,1_+,1_+,1_+,1,1,0,-1,0,0)$ & $\frac{1}{2}$ & $\frac{37}{4}$ & $\frac{647}{8}-\frac{\pi^{2}}{2}+4 \zeta(3)$ \\[1pt]
20 & $\mathcal{S}$ & $(1_+,1,1,0,1,1,1,0,0,0)$ & $4$ & $56$ & $464-4\pi^2$ \\[1pt]
21 & $\mathcal{S}$ & $(1_+,1_+,1,0,1,1,1,0,0,0)$ & $16$ & $-\frac{64}{3}(-11+2\ln 2)$ & $1407.75(5)$ \\[1pt]
22 & $\mathcal{S}$ & $(1_+,1_+,1_+,0,1,1,1,0,0,0)$ & $36$ & $-4(-134+32\ln 2)$ & $2890.61(6)$ \\[1pt]
23 & $\mathcal{S}$ & $(1_+,1_+,1_+,0_+,1,1,1,0,0,0)$ & $6$ & $90$ & $711.98(4)$ \\[1pt]
24 & $\mathcal{S}$ & $(1_+,1_+,1_+,0_{++},1,1,1,0,0,0)$ & $36$ & $-4(-134+32\ln 2)$ & $2901.23(6)$ \\[1pt]
25 & $\mathcal{C}$ & $(1,1,1,1_+,1,0,0,0,0,1)$ & $0$ & $-1$ & $-\frac{33}{2}$ \\[1pt]
26 & $\mathcal{C}$ & $(1,1_+,1_-,1_+,1,0,0,0,0,1)$ & $10$ & $133$ & $912.22(5)$ \\[1pt]
27 & $\mathcal{C}$ & $(1_+,1_+,1,1_+,1,0,0,0,0,1)$ & $6$ & $78$ & $592-6\pi^2$ \\[1pt]
28 & $\mathcal{C}$ & $(1_+,1_+,1_+,1_+,1,0,0,0,0,1)$ & $24$ & $\frac{4}{3}(245-32\ln 2)$ & $1903.24(6)$ \\[1pt]
29 & $\mathcal{U}$ & $(1_+,1_+,1,1,1,1,1,-1,0,0)$ & $4$ & $-\frac{8}{3}(-23+8\ln 2)$ & $309.090(8)$ \\[1pt]
30 & $\mathcal{U}$ & $(1_+,1_+,1,2,1,1,1,-2,0,0)$ & $\frac{5}{3}$ & $\frac{1}{9}(343-9\pi^2-96\ln 2)$ & $146.2501(12)$ \\[1pt]
31 & $\mathcal{U}$ & $(1_+,1_+,1_+,1,1,1,1,-1,0,0)$ & $9$ & $\frac{2}{3}(205-64\ln 2)$ & $689.46(5)$ \\[1pt]
32 & $\mathcal{U}$ & $(1_+,1_+,1_+,2,1,1,1,-2,0,0)$ & $3$ & $\frac{1}{18}(1277-27\pi^2-320\ln 2)$ & $313.544(27)$ \\[1pt]
33 & $\mathcal{U}$ & $(1_+,1_+,1_+,2,1,1,1,-1,-1,0)$ & $\frac{13}{4}$ & $\frac{1}{18}(929-6\pi^2-224\ln 2)$ & $255.6749(13)$ \\[1pt]
34 & $\mathcal{U}$ & $(1_+,1_+,1_+,3,1,1,1,-1,-1,-1)$ & $\frac{7}{6}$ & $\frac{1}{144}(1580+81\pi^2-384\ln 2)$ & $95.958(11)$ \\[1pt]
35 & $\mathcal{U}$ & $(1_+,1_+,1_+,1_+,1,1,1,-1,0,0)$ & $-2$ & $- \frac{47}{2}$ & $-126.866(23)$ \\[1pt]
36 & $\mathcal{E}$ & $(1_+,1_-,1_+,1,1,1,0,0,-1,1)$ & $\frac{9}{2}$ & $\frac{227}{4}$ & $362.060(27)$ \\[1pt]
37 & $\mathcal{E}$ & $(1_+,1,1_+,1,1,1,0,-1,0,1)$ & $\frac{5}{2}$ & $\frac{141}{4}$ & $272.948(9)$ \\[1pt]
38 & $\mathcal{E}$ & $(1_+,1,1_+,1,1,1,0,0,-1,1)$ & $- \frac{1}{4}$ & $- \frac{29}{8}$ & $-35.555(27)$ \\[1pt]
39 & $\mathcal{E}$ & $(1_+,1,1_+,1_+,1,1,0,-1,0,1)$ & $2$ & $\frac{69}{2}$ & $293.97(5)$ \\[1pt]
40 & $\mathcal{E}$ & $(1_+,1,1_+,1_+,1,1,0,0,-1,1)$ & $0$ & $- \frac{9}{4}$ & $-35.039(23)$ \\[1pt]
41 & $\mathcal{E}$ & $(1_+,1_+,1,1,1,1,0,0,-1,1)$ & $\frac{1}{2}$ & $\frac{1}{12}(25+128\ln 2)$ & $67.898(21)$ \\[1pt]
42 & $\mathcal{E}$ & $(1_+,1_+,1,1_+,1,1,0,0,-1,1)$ & $\frac{1}{2}$ & $\frac{13}{2}$ & $38.702(30)$ \\[1pt]
43 & $\mathcal{E}$ & $(1_+,1_+,1_+,1,1,1,0,-1,0,1)$ & $15$ & $\frac{1}{2}(437-128\ln 2)$ & $1093.570(29)$ \\[1pt]
44 & $\mathcal{E}$ & $(1_+,1_+,1_+,1,1,1,0,0,-1,1)$ & $\frac{9}{2}$ & $\frac{1}{12}(649+128\ln 2)$ & $397.67(6)$ \\[1pt]
45 & $\mathcal{E}$ & $(1_+,1_+,1_+,1_+,1,1,-1,0,0,1)$ & $0$ & $0$ & $-8.996(14)$ \\[1pt]
46 & $\mathcal{E}$ & $(1_+,1_+,1_+,1_+,1,1,0,-1,0,1)$ & $1$ & $20$ & $190.422(24)$ \\[1pt]
47 & $\mathcal{E}$ & $(1_+,1_+,1_+,1_+,1,1,0,0,-1,1)$ & $\frac{9}{2}$ & $\frac{113}{2}$ & $350.953(17)$ \\[1pt]
48 & $\mathcal{Z}$ & $(1,1_+,1_+,1,1,1,0,0,1,-1)$ & $\frac{1}{2}$ & $\frac{37}{4}$ & $68.911(31)$ \\[1pt]
49 & $\mathcal{Z}$ & $(1_+,1,1_+,1,1,1,0,0,1,-1)$ & $\frac{1}{4}$ & $\frac{41}{8}$ & $46.256(5)$ \\[1pt]
50 & $\mathcal{Z}$ & $(1_+,1_+,1_+,1,1,1,-1,0,1,0)$ & $3$ & $\frac{1}{6}(289-64\ln 2)$ & $289.253(18)$ \\[1pt]
51 & $\mathcal{Z}$ & $(1_+,1_+,1_+,1,1,1,0,-1,1,0)$ & $\frac{9}{2}$ & $\frac{1}{12}(835-256\ln 2)$ & $367.196(15)$ \\[1pt]
52 & $\mathcal{Z}$ & $(1_+,1_+,1_+,1,1,1,0,0,1,-1)$ & $\frac{3}{2}$ & $\frac{1}{12}(305-128\ln 2)$ & $121.484(17)$ \\[1pt]
53 & $\mathcal{Z}$ & $(1_+,1_+,1_+,1_+,1,1,0,-1,1,0)$ & $- \frac{3}{2}$ & $- \frac{75}{4}$ & $-109.986(20)$ \\[1pt]
54 & $\mathcal{Z}$ & $(1_+,1_+,1_+,1_+,1,1,0,0,1,-1)$ & $-1$ & $- \frac{55}{4}$ & $-92.320(21)$ \\[1pt]
55 & $\mathcal{P}$ & $(1_+,1,1_+,1,1,1,1,1,-2,0)$ & $4$ & $\frac{146}{3}$ & $303.21(4)$ \\[1pt]
56 & $\mathcal{P}$ & $(1_+,1,1_+,1,1,1,1,1,-1,-1)$ & $\frac{15}{4}$ & $\frac{1037}{24}$ & $253.665(23)$ \\[1pt]
57 & $\mathcal{P}$ & $(1_+,1,1_+,1,1,1,1,1,0,-2)$ & $\frac{9}{2}$ & $\frac{215}{4}$ & $331.13(4)$ \\[1pt]
58 & $\mathcal{P}$ & $(1_+,1_+,1_+,1,1,1,1,1,-2,0)$ & $\frac{11}{2}$ & $\frac{1}{18}(1199+64\ln 2)$ & $431.24(6)$ \\[1pt]
59 & $\mathcal{P}$ & $(1_+,1_+,1_+,1,1,1,1,1,-1,-1)$ & $4$ & $\frac{1}{18}(847+32\ln 2)$ & $289.36(17)$ \\[1pt]
60 & $\mathcal{W}$ & $(1_+,1_-,1_+,1,1,1,-2,0,1,1)$ & $9$ & $\frac{1}{24}(2875-256\ln 2)$ & $726.882(35)$ \\[1pt]
61 & $\mathcal{W}$ & $(1_+,1_-,1_+,1,1,1,-1,-1,1,1)$ & $\frac{3}{4}$ & $\frac{95}{8}$ & $98.04(4)$ \\[1pt]
62 & $\mathcal{W}$ & $(1_+,1_-,1_+,1,1,1,0,-2,1,1)$ & $13$ & $\frac{1}{3}(557-128\ln 2)$ & $1019.13(4)$ \\[1pt]
63 & $\mathcal{W}$ & $(1_+,1,1_+,1,1,1,-2,0,1,1)$ & $\frac{1}{2}$ & $\frac{31}{4}$ & $72.31(4)$ \\[1pt]
64 & $\mathcal{W}$ & $(1_+,1,1_+,1,1,1,0,-2,1,1)$ & $\frac{5}{2}$ & $\frac{69}{2}$ & $261.701(14)$ \\[1pt]
65 & $\mathcal{W}$ & $(1_+,1,1_+,1_+,1,1,-1,-1,1,1)$ & $\frac{1}{4}$ & $\frac{29}{8}$ & $25.970(18)$ \\[1pt]
66 & $\mathcal{W}$ & $(1_+,1,1_+,1_+,1,1,0,-2,1,1)$ & $3$ & $\frac{173}{4}$ & $342.25(5)$ \\[1pt]
67 & $\mathcal{W}$ & $(1_+,1_+,1,1_+,1,1,-1,-1,1,1)$ & $- \frac{1}{4}$ & $- \frac{19}{8}$ & $-7.446(16)$ \\[1pt]
68 & $\mathcal{W}$ & $(1_+,1_+,1,1_+,1,1,0,-2,1,1)$ & $1$ & $\frac{29}{2}$ & $113.140(32)$ \\[1pt]
69 & $\mathcal{W}$ & $(1_+,1_+,1_+,1,1,1,-2,0,1,1)$ & $9$ & $\frac{1}{24}(2875-256\ln 2)$ & $727.94(8)$ \\[1pt]
70 & $\mathcal{W}$ & $(1_+,1_+,1_+,1,1,1,-1,-1,1,1)$ & $\frac{3}{4}$ & $\frac{95}{8}$ & $95.378(35)$ \\[1pt]
71 & $\mathcal{W}$ & $(1_+,1_+,1_+,1,1,1,0,-2,1,1)$ & $13$ & $\frac{1}{3}(557-128\ln 2)$ & $997.17(4)$ \\[1pt]
72 & $\mathcal{W}$ & $(1_+,1_+,1_+,1_+,1,1,-2,0,1,1)$ & $\frac{3}{2}$ & $\frac{159}{8}$ & $139.50(6)$ \\[1pt]
73 & $\mathcal{W}$ & $(1_+,1_+,1_+,1_+,1,1,-1,-1,1,1)$ & $- \frac{1}{4}$ & $- \frac{19}{8}$ & $-13.510(23)$ \\[1pt]
74 & $\mathcal{W}$ & $(1_+,1_+,1_+,1_+,1,1,0,-2,1,1)$ & $3$ & $47$ & $370.135(27)$ \\[1pt]
75 & $\mathcal{H}$ & $(1,1_+,1_-,1,1,1,1,1,1,-3)$ & $-5$ & $\frac{1}{3}(-193+64\ln 2)-\kappa_{\mathrm{IR}}$ & $-307.10(17)$ \\[1pt]
76 & $\mathcal{H}$ & $(1,1_+,1,1,1,1,1,1,1,-3)$ & $0$ & $0$ & $1.183(15)$ \\[1pt]
77 & $\mathcal{H}$ & $(1,1_+,1_+,1,1,1,1,1,1,-3)$ & $-5$ & $-51-32\ln 2-\kappa_{\mathrm{IR}}$ & $-493.04(14)$ \\[1pt]
78 & $\mathcal{H}^*$ & $(-3_+,1_+,1_+,1,1,1,1,1,1,1)$ & $210$ & $\frac{1}{2}(6161-896\ln 2)$ & $18770.6(10)$ \\[1pt]
\end{longtable}
\endgroup

The poles at $d=3$ in Tables~\ref{tab:c410} and~\ref{tab:c411} also require terms up to $O(\varepsilon)$ for $\dot{\mathcal{I}}_{20}$ and $O(\varepsilon^2)$ for $\dot{\mathcal{I}}_{25}$. These additional terms are
\begin{align}
\label{eq:higherOrder20}
 \left.\dot{\mathcal{I}}_{20}\right|_{\varepsilon}
 &=\frac{4}{(4\pi)^8}\left(\frac{\bar\Lambda}{2}\right)^{8\varepsilon}
   \left(744-14\pi^2-\frac{58}{3}\zeta(3)\right)\varepsilon,\\
\label{eq:higherOrder25}
 \left.\dot{\mathcal{I}}_{25}\right|_{\varepsilon,\varepsilon^2}
 &=\frac{1}{(4\pi)^8}\left(\frac{\bar\Lambda}{2}\right)^{8\varepsilon}
   \left[\left(\pi^2-\frac{631}{4}\right)\varepsilon
   +\left(-\frac{9181}{8}+\frac{33}{2}\pi^2+\frac{76}{3}\zeta(3)\right)\varepsilon^2\right].
\end{align}

\section{Numerator decompositions for the nine-propagator masters}
\label{app:masterdecompositions}

For the local UV subtraction in dLTD, we rewrite each of the four nine-propagator masters as
\begin{equation}
\dot{\mathcal{I}}_j
=\dot{\mathcal{I}}_j^{\mathrm{loc}}
+\dot{\mathcal{I}}_j^{\mathrm{cont}},
\qquad j=75,76,77,78.
\label{eq:bugblatterDecomposition}
\end{equation}
The first term retains all nine propagators, with one numerator momentum on each of six distinct lines. The second collects terms in which an inverse propagator cancels a denominator, contracting the corresponding line.

\subsection{Topology \texorpdfstring{$\mathcal{H}$}{H}}

With the routing of Eq.~\eqref{eq:momentafamily}, the three $\mathcal{H}$ masters read
\begin{equation}
\dot{\mathcal{I}}_j=\int_j\frac{(P_2\cdot P_3)^3}{\prod_{a=1}^{9}P_a^2},
\qquad j=75,76,77.
\label{eq:bugblatterMasters}
\end{equation}
Here $\int_j$ denotes the four-loop measure with signature $(0,1,\eta_3,0)$, where $\eta_3=-1,0,1$ for $j=75,76,77$, respectively. To distribute the three factors of $P_2\cdot P_3$ over distinct pairs of lines, we use $P_6-P_7=P_2-P_3=P_9-P_8$. Squaring these differences gives
\begin{equation}
\begin{split}
(P_2\cdot P_3)^3
={}&(P_2\cdot P_3)
\left[P_6\cdot P_7+\frac{P_2^2+P_3^2-P_6^2-P_7^2}{2}\right]
\\
&\times\left[P_8\cdot P_9+\frac{P_2^2+P_3^2-P_8^2-P_9^2}{2}\right].
\end{split}
\label{eq:bugblatterNumerator}
\end{equation}
Keeping the scalar product from each bracket gives
\begin{equation}
\dot{\mathcal{I}}_j^{\mathrm{loc}}
=\int_j
\frac{(P_2\cdot P_3)(P_6\cdot P_7)(P_8\cdot P_9)}
{\prod_{a=1}^{9}P_a^2}.
\label{eq:bugblatterLocalNumerator}
\end{equation}
We identify equivalent contractions using the loop-momentum shifts of Section~\ref{sec:algorithm} and drop scaleless integrals in dimensional regularization. Reducing the result for each chemical-potential assignment to the master basis of Eq.~\eqref{eq:p4dotted} gives
\begin{align}
\dot{\mathcal{I}}_{75}^{\mathrm{cont}}
={}&\frac14\dot{\mathcal{I}}_{7}
+\frac14\dot{\mathcal{I}}_{11}
+\frac14\dot{\mathcal{I}}_{16}
+\frac38\dot{\mathcal{I}}_{21}
-2\dot{\mathcal{I}}_{26}
+\frac14\dot{\mathcal{I}}_{28}
-\frac32\dot{\mathcal{I}}_{29}
-\frac12\dot{\mathcal{I}}_{45}
+\dot{\mathcal{I}}_{46}
+2\dot{\mathcal{I}}_{47}
\notag\\
&+\frac32\dot{\mathcal{I}}_{48}
+\frac12\dot{\mathcal{I}}_{50}
-\frac12\dot{\mathcal{I}}_{51}
-\dot{\mathcal{I}}_{52}
-3\dot{\mathcal{I}}_{56}
+\dot{\mathcal{I}}_{57},
\label{eq:bugblatterContracted114}
\\
\dot{\mathcal{I}}_{76}^{\mathrm{cont}}
={}&-\frac{1}{8(d-2)}\dot{\mathcal{I}}_{8}
+\frac{d^2-4d+7}{8d(d-3)}\dot{\mathcal{I}}_{20}
-\frac{29d^3-135d^2+191d-77}{16d(d-3)^2}\dot{\mathcal{I}}_{25}
\notag\\
&+\frac{d+1}{16d}\dot{\mathcal{I}}_{27}
+\frac{d+1}{4d}\bigl(\dot{\mathcal{I}}_{49}-\dot{\mathcal{I}}_{42}\bigr),
\label{eq:bugblatterContracted115}
\\
\dot{\mathcal{I}}_{77}^{\mathrm{cont}}
={}&\frac18\dot{\mathcal{I}}_{7}
+\frac14\dot{\mathcal{I}}_{11}
+\frac14\dot{\mathcal{I}}_{16}
-\frac38\dot{\mathcal{I}}_{21}
-\frac12\dot{\mathcal{I}}_{26}
+\frac32\dot{\mathcal{I}}_{29}
-\frac32\dot{\mathcal{I}}_{48}
-\frac12\dot{\mathcal{I}}_{50}
+\frac12\dot{\mathcal{I}}_{51}
\notag\\
&+\dot{\mathcal{I}}_{52}
-3\dot{\mathcal{I}}_{56}
+\dot{\mathcal{I}}_{57}.
\label{eq:bugblatterContracted116}
\end{align}
For $j=76$, the reduction to the master basis introduces a simple and a double pole at $d=3$. The finite part therefore requires $\dot{\mathcal{I}}_{20}$ up to $O(\varepsilon)$ and $\dot{\mathcal{I}}_{25}$ up to $O(\varepsilon^2)$, as given in Appendix~\ref{app:resultsmasters}.

\subsection{Topology \texorpdfstring{$\mathcal{H}^*$}{H*}}

In $\dot{\mathcal{I}}_{78}$ the propagators carry the momenta $P_2,\ldots,P_{10}$, while the numerator is $(P_1^2)^3$. Using $P_1=P_2+P_8=P_3+P_9=P_4+P_5$ gives
\begin{equation}
\begin{split}
(P_1^2)^3
={}&(P_2^2+P_8^2+2P_2\cdot P_8)(P_3^2+P_9^2+2P_3\cdot P_9)\\
&\times(P_4^2+P_5^2+2P_4\cdot P_5).
\end{split}
\end{equation}
Taking the cross term from each factor gives
\begin{equation}
\dot{\mathcal{I}}_{78}^{\mathrm{loc}}
=\int_{\{P_1P_2P_3\}P_4}
\frac{8(P_2\cdot P_8)(P_3\cdot P_9)(P_4\cdot P_5)}
{\prod_{a=2}^{10}P_a^2}.
\end{equation}
The remaining terms reduce to
\begin{equation}
\begin{split}
\dot{\mathcal{I}}_{78}^{\mathrm{cont}}
={}&-3\dot{\mathcal{I}}_{7}+6\dot{\mathcal{I}}_{11}
-2\dot{\mathcal{I}}_{23}+4\dot{\mathcal{I}}_{24}-6\dot{\mathcal{I}}_{28}
+6\dot{\mathcal{I}}_{36}-6\dot{\mathcal{I}}_{39}-12\dot{\mathcal{I}}_{40}\\
&+18\dot{\mathcal{I}}_{41}-6\dot{\mathcal{I}}_{50}
+18\dot{\mathcal{I}}_{51}-6\dot{\mathcal{I}}_{52}
+12\dot{\mathcal{I}}_{60}+12\dot{\mathcal{I}}_{74}.
\end{split}
\label{eq:hstarContracted}
\end{equation}

\subsection{Results for the localized contributions}

Up to the finite term, the dLTD results including the integrated counterterms read
\begin{align}
\dot{\mathcal{I}}_{75}^{\mathrm{loc}}
&= \frac{-3}{4(4\pi)^8}\left(\frac{\bar\Lambda}{2}\right)^{8\varepsilon}
   \biggl(\frac{1}{\varepsilon^2}+\frac{79+8\kappa_{\mathrm{IR}}}{6\varepsilon}+76.71(11)\biggr), \\
\dot{\mathcal{I}}_{76}^{\mathrm{loc}}
&= \frac{-3}{8(4\pi)^8}\left(\frac{\bar\Lambda}{2}\right)^{8\varepsilon}
   \biggl(\frac{1}{\varepsilon^2}+\frac{79}{6\varepsilon}+82.227(30)\biggr), \\
\dot{\mathcal{I}}_{77}^{\mathrm{loc}}
&= \frac{-3}{4(4\pi)^8}\left(\frac{\bar\Lambda}{2}\right)^{8\varepsilon}
   \biggl(\frac{1}{\varepsilon^2}+\frac{79+8\kappa_{\mathrm{IR}}}{6\varepsilon}+102.06(13)\biggr), \\
\dot{\mathcal{I}}_{78}^{\mathrm{loc}}
&= \frac{18}{(4\pi)^8}\left(\frac{\bar\Lambda}{2}\right)^{8\varepsilon}
   \biggl(\frac{1}{\varepsilon}+9.789(15)\biggr).
\end{align}
The common IR-pole contribution $\kappa_{\mathrm{IR}}=1.0655(20)$ is obtained in Appendix~\ref{app:bugblatterIR}.

\section{Local infrared subtraction of the \texorpdfstring{$\mathcal{H}$}{H} integrals}
\label{app:bugblatterIR}

We now construct the local IR subtraction for $\dot{\mathcal{I}}_{75}^{\mathrm{loc}}$ and $\dot{\mathcal{I}}_{77}^{\mathrm{loc}}$ of Eq.~\eqref{eq:bugblatterLocalNumerator}. Both diverge logarithmically when the three exchanged bosonic momenta $P_1$, $P_4$, and $P_5=P_1-P_4$ become soft simultaneously.

\subsection{Local infrared counterterms}

We perform the energy integrations using dLTD and denote the resulting spatial integrand of $\dot{\mathcal{I}}_j^{\mathrm{loc}}$ by $f_j$. Let $f_j^{\mathrm{UV}}$ denote the sum of its local UV counterterms, constructed with an auxiliary mass $m_{\mathrm{UV}}>0$ and including the subtractions required for UV subdivergences. The IR counterterm $f_j^{\mathrm{IR}}$ is obtained by retaining the leading soft contribution to the UV-subtracted integrand under the simultaneous rescaling of the bosonic momenta
\begin{equation}
(\mathbf{p}_1,\mathbf{p}_4)\longmapsto
(\lambda\mathbf{p}_1,\lambda\mathbf{p}_4),
\qquad \lambda\to0.
\label{eq:bugblatterSoftScaling}
\end{equation}
This also scales $\mathbf{p}_5=\mathbf{p}_1-\mathbf{p}_4$. The expansion is made after the energy integrations, so that the subtraction acts locally in the spatial integration variables used for the numerical evaluation.

The counterterm obtained from the leading soft expansion reproduces the logarithmic IR divergence. Its bosonic radial integration is scaleless, and hence
\begin{equation}
\int_{\mathbf{p}_1\mathbf{p}_2\mathbf{p}_3\mathbf{p}_4}
f_j^{\mathrm{IR}}=0
\qquad\text{in dimensional regularization}.
\label{eq:bugblatterScaleless}
\end{equation}
This vanishing integral represents a cancellation between UV and IR poles. Consequently, subtracting $f_j^{\mathrm{IR}}$ alone would introduce a UV divergence into the numerical remainder. We therefore construct a further counterterm $f_j^{\mathrm{IR,UV}}$ that reproduces the UV limit of $f_j^{\mathrm{IR}}$. A common auxiliary mass $m_{\mathrm{IR}}>0$ in its three bosonic propagators makes it IR integrable, as shown in Eq.~\eqref{eq:bugblatterHTLCounterterm}.

For clarity, we define the integrated subtraction terms by
\begin{align}
\dot{\mathcal{I}}_j^{\mathrm{UV}}(m_{\mathrm{UV}},\varepsilon)
&=\int_{\mathbf{p}_1\mathbf{p}_2\mathbf{p}_3\mathbf{p}_4}
f_j^{\mathrm{UV}},
&
\dot{\mathcal{I}}_j^{\mathrm{IR,UV}}(m_{\mathrm{IR}},\varepsilon)
&=\int_{\mathbf{p}_1\mathbf{p}_2\mathbf{p}_3\mathbf{p}_4}
f_j^{\mathrm{IR,UV}}.
\label{eq:bugblatterIntegratedDefinitions}
\end{align}
Up to the finite term in the $\varepsilon$ expansion, the individual masters are then reconstructed as
\begin{equation}
\begin{split}
\dot{\mathcal{I}}_j
={}&\left.
\int_{\mathbf{p}_1\mathbf{p}_2\mathbf{p}_3\mathbf{p}_4}
\left[f_j-f_j^{\mathrm{UV}}-f_j^{\mathrm{IR}}+f_j^{\mathrm{IR,UV}}\right]
\right|_{d=3}
\\
&+\dot{\mathcal{I}}_j^{\mathrm{UV}}(m_{\mathrm{UV}},\varepsilon)
-\dot{\mathcal{I}}_j^{\mathrm{IR,UV}}(m_{\mathrm{IR}},\varepsilon)
+\dot{\mathcal{I}}_j^{\mathrm{cont}}(\varepsilon)
+O(\varepsilon),
\qquad j\in\{75,77\}.
\end{split}
\label{eq:bugblatterSubtraction}
\end{equation}
The spatial integral of the finite remainder in square brackets is evaluated numerically with $d=3$. The counterterms are integrated in dimensional regularization, while the contracted contributions are assembled from the master-integral $\varepsilon$-expansions collected in Appendix~\ref{app:resultsmasters}.

\subsection{Integrated infrared counterterm}

The integral defining $\dot{\mathcal{I}}_j^{\mathrm{IR,UV}}$ has the same vertex structure as the two-loop HTL-resummed vacuum graph containing two three-gluon HTL vertices connected by three gluon propagators, evaluated in Ref.~\cite{Gorda:2021kme}. Here the HTL-resummed propagators are replaced by propagators with the common auxiliary mass $m_{\mathrm{IR}}$. To relate this four-momentum representation to the counterterm constructed after energy integration, we assume that the soft expansion commutes with the bosonic energy integrations. In Appendix~\ref{sec:E3}, we test this assumption at the level of the
IR pole by independently extracting its coefficient from the
$\ln m_{\rm IR}$ dependence of the numerical integrals.

For the three-gluon HTL vertex with incoming momenta $P$, $Q$, and $-P-Q$, we factor out $m_{\mathrm E}^2(d)$ and define the remaining tensor function by
\begin{equation}
\Gamma_{\mathrm{HTL}}^{\alpha\beta\gamma}(P,Q)
=\int_{\hat{\mathbf v}}V^\alpha V^\beta V^\gamma
\left[
\frac{iQ_0}{(Q\cdot V)((P+Q)\cdot V)}
-\frac{iP_0}{(P\cdot V)((P+Q)\cdot V)}
\right].
\label{eq:bugblatterHTLVertex}
\end{equation}
Here $V=(-i,\hat{\mathbf v})$ and $\int_{\hat{\mathbf v}}$ is the normalized angular average over a unit vector in $d$ spatial dimensions, $\int_{\hat{\mathbf v}}1=1$. We use the HTL conventions of Ref.~\cite{Gorda:2021kme}. With $\mu=1$, the dimensionally regulated screening mass in these conventions reads
\begin{equation}
m_{\mathrm E}^2(d)
=g^2N_f
\left(\frac{e^{\gamma_{\mathrm E}}\bar\Lambda^2}{4\pi}\right)^{(3-d)/2}
\frac{2}{(4\pi)^{d/2}\Gamma(d/2)}.
\label{eq:bugblatterDebyeMass}
\end{equation}
The factor $m_{\mathrm E}^2(d)/(-8g^2N_f)$ converts the HTL angular function to the normalization of the fermion triangles entering the master integrals. Their leading soft contributions are identical for the two chemical-potential assignments, giving
\begin{equation}
\dot{\mathcal{I}}_j^{\mathrm{IR,UV}}(m_{\mathrm{IR}},\varepsilon)
=\left[\frac{m_{\mathrm E}^2(d)}{-8g^2N_f}\right]^2
\int_{PQ}
\frac{\bigl[\Gamma_{\mathrm{HTL}}^{\alpha\beta\gamma}(P,Q)\bigr]^2}
{(P^2+m_{\mathrm{IR}}^2)(Q^2+m_{\mathrm{IR}}^2)((P+Q)^2+m_{\mathrm{IR}}^2)},
\label{eq:bugblatterHTLCounterterm}
\end{equation}
for $j=75,77$, with repeated Lorentz indices contracted. The mass makes this counterterm IR integrable while preserving its logarithmic UV divergence. It is an auxiliary subtraction scale and is unrelated to physical screening of the original massless propagators.

To separate the overall bosonic momentum scale, we follow the parametrization of Ref.~\cite{Gorda:2021kme} and write
\begin{equation}
|P|=X\sin\chi,\qquad |Q|=X\cos\chi,
\qquad X\in[0,\infty),\quad \chi\in[0,\pi/2].
\label{eq:bugblatterRadialVariables}
\end{equation}
Define the polar angles by $P_0=|P|\cos\Phi_P$ and $Q_0=|Q|\cos\Phi_Q$, and let $\cos\theta=\hat{\mathbf p}\cdot\hat{\mathbf q}$. Then
\begin{equation}
w=\cos\Phi_P\cos\Phi_Q+\sin\Phi_P\sin\Phi_Q\cos\theta,
\qquad
(P+Q)^2=X^2(1+2\sin\chi\cos\chi\,w).
\label{eq:bugblatterAngularVariables}
\end{equation}
After integrating the overall spatial orientation, the remaining angular measure and normalization are
\begin{align}
\int_\Omega
&\equiv\int_0^\pi\mathrm d\Phi_P\,(\sin\Phi_P)^{d-1}
\int_0^\pi\mathrm d\Phi_Q\,(\sin\Phi_Q)^{d-1}
\int_0^\pi\mathrm d\theta\,(\sin\theta)^{d-2},
\notag\\*
C(d)
&=\left(\frac{e^{\gamma_{\mathrm E}}\bar\Lambda^2}{4\pi}\right)^{3-d}
\frac{4\pi^{d-1/2}}
{(2\pi)^{2d+2}\Gamma(d/2)\Gamma((d-1)/2)}.
\label{eq:bugblatterAngularMeasure}
\end{align}
The homogeneity of the HTL vertex allows us to define the angular tensor
$\widehat\Gamma_{\mathrm{HTL}}^{\alpha\beta\gamma}(\chi,\Omega)
=X\Gamma_{\mathrm{HTL}}^{\alpha\beta\gamma}(P,Q)$, which is independent of $X$. Introducing
\begin{equation}
M_1^2=\frac{m_{\mathrm{IR}}^2}{\sin^2\chi},
\qquad
M_2^2=\frac{m_{\mathrm{IR}}^2}{\cos^2\chi},
\qquad
M_3^2=\frac{m_{\mathrm{IR}}^2}{1+2\sin\chi\cos\chi\,w},
\label{eq:bugblatterRadialMasses}
\end{equation}
we obtain
\begin{equation}
\begin{split}
\dot{\mathcal{I}}_j^{\mathrm{IR,UV}}
={}&C(d)\left[\frac{m_{\mathrm E}^2(d)}{-8g^2N_f}\right]^2
\int_\Omega\int_0^{\pi/2}\mathrm d\chi\,
\frac{(\sin\chi)^{d-2}(\cos\chi)^{d-2}}
{1+2\sin\chi\cos\chi\,w}
\bigl[\widehat\Gamma_{\mathrm{HTL}}^{\alpha\beta\gamma}(\chi,\Omega)\bigr]^2
\\
&\times\int_0^\infty\mathrm dX\,
\frac{X^{2d-1}}{(X^2+M_1^2)(X^2+M_2^2)(X^2+M_3^2)}.
\end{split}
\label{eq:bugblatterCountertermRadial}
\end{equation}
The radial integral can be performed analytically:
\begin{equation}
\int_0^\infty\mathrm dX\,
\frac{X^{2d-1}}{\prod_{a=1}^3(X^2+M_a^2)}
=\frac{\pi}{2}\csc(\pi d)
\sum_{a=1}^3
\frac{(M_a^2)^{d-1}}{\prod_{b\ne a}(M_a^2-M_b^2)}.
\label{eq:bugblatterRadialIntegral}
\end{equation}
The right-hand side is understood by continuity when two masses coincide. At $d=3$ the sum equals unity, while $\frac{\pi}{2}\csc(\pi d)=1/(4\varepsilon)+O(\varepsilon)$ for $d=3-2\varepsilon$, making the UV pole explicit.

Writing the remaining angular integral as an $\varepsilon$ expansion defines
\begin{equation}
\dot{\mathcal{I}}_j^{\mathrm{IR,UV}}
=\frac{\pi}{2}\csc(\pi d)\,C(d)
\left[\frac{m_{\mathrm E}^2(d)}{-8g^2N_f}\right]^2
\left[\bar b_0+\varepsilon\bar b_1(m_{\mathrm{IR}})+O(\varepsilon^2)\right].
\label{eq:bugblatterAngularCoefficients}
\end{equation}
Numerical evaluation of the angular coefficients gives
\begin{equation}
\bar b_0=5.258(10),
\qquad
\bar b_1(m_{\mathrm{IR}})
=-21.033(41)\ln m_{\mathrm{IR}}-7.466(22).
\label{eq:bugblatterAngularResults}
\end{equation}
The dependence on the auxiliary mass also follows directly from Eq.~\eqref{eq:bugblatterRadialIntegral}: the radial integral scales as $m_{\mathrm{IR}}^{2d-6}=m_{\mathrm{IR}}^{-4\varepsilon}$, implying
$\bar b_1(m_{\mathrm{IR}})=\bar b_1(1)-4\bar b_0\ln m_{\mathrm{IR}}$.
Expanding all prefactors yields
\begin{equation}
\begin{split}
\dot{\mathcal{I}}_j^{\mathrm{IR,UV}}(m_{\mathrm{IR}},\varepsilon)
={}&\frac{-5}{(4\pi)^8}\left(\frac{\bar\Lambda}{2}\right)^{8\varepsilon}
\\
&\times\left[-\frac{0.2131(4)}{\varepsilon}
+0.8524(17)\ln m_{\mathrm{IR}}
-1.2714(31)+O(\varepsilon)\right].
\end{split}
\label{eq:bugblatterIntegratedResult}
\end{equation}
The logarithms are understood in units of the chemical potential, which has been set to unity.

\subsection{Reconstruction and auxiliary-mass independence}
\label{sec:E3}

To make the dependence on the auxiliary masses explicit, we write the localized part $\dot{\mathcal{I}}_j^{\mathrm{loc}}=\dot{\mathcal{I}}_j-\dot{\mathcal{I}}_j^{\mathrm{cont}}$ of Eq.~\eqref{eq:bugblatterSubtraction} in the same prefactor convention as Appendix~\ref{app:masterdecompositions}:
\begin{equation}
\dot{\mathcal{I}}_j^{\mathrm{loc}}
=\frac{-3}{4(4\pi)^8}\left(\frac{\bar\Lambda}{2}\right)^{8\varepsilon}
\biggl[\frac{1}{\varepsilon^2}
+\frac{79+8\kappa_{\mathrm{IR}}}{6\varepsilon}
+c_j^{\mathrm{loc}}
+O(\varepsilon)\biggr],
\qquad j\in\{75,77\},
\label{eq:bugblatterLocExpansion}
\end{equation}
where $\kappa_{\mathrm{IR}}=5\times 0.2131(4)=1.0655(20)$ is the IR-pole coefficient from Eq.~\eqref{eq:bugblatterIntegratedResult}, and the finite part decomposes as
\begin{equation}
c_j^{\mathrm{loc}}
=c_j^{\mathrm{num}}(m_{\mathrm{UV}},m_{\mathrm{IR}})
+c^{\mathrm{UV}}(m_{\mathrm{UV}})
-c^{\mathrm{IR,UV}}(m_{\mathrm{IR}}).
\label{eq:bugblatterLocFinite}
\end{equation}
Here $c_j^{\mathrm{num}}(m_{\mathrm{UV}},m_{\mathrm{IR}})$ denotes the rescaled finite spatial integral,
\begin{equation}
c_j^{\mathrm{num}}(m_{\mathrm{UV}},m_{\mathrm{IR}})
\equiv -\frac{4}{3}(4\pi)^8
\left.\int_{\mathbf{p}_1\mathbf{p}_2\mathbf{p}_3\mathbf{p}_4}
\left[f_j-f_j^{\mathrm{UV}}-f_j^{\mathrm{IR}}+f_j^{\mathrm{IR,UV}}\right]
\right|_{d=3}.
\label{eq:bugblatterNumDef}
\end{equation}
Both integrated counterterms are identical for $j=75$ and $j=77$. The dimensionally regulated UV counterterm reads
\begin{equation}
\dot{\mathcal{I}}_j^{\mathrm{UV}}(m_{\mathrm{UV}},\varepsilon)
=\frac{-3}{4(4\pi)^8}\left(\frac{\bar\Lambda}{2}\right)^{8\varepsilon}
\biggl[\frac{1}{\varepsilon^2}+\frac{79}{6\varepsilon}
+c^{\mathrm{UV}}(m_{\mathrm{UV}})+O(\varepsilon)\biggr],
\label{eq:bugblatterUVCounterterm}
\end{equation}
with finite part
\begin{equation}
c^{\mathrm{UV}}(m_{\mathrm{UV}})
=76.529-(18-8\ln 2)\ln m_{\mathrm{UV}}-4\ln^2 m_{\mathrm{UV}},
\label{eq:bugblatterUVFinite}
\end{equation}
while rewriting Eq.~\eqref{eq:bugblatterIntegratedResult} in the normalization of Eq.~\eqref{eq:bugblatterLocExpansion} gives
\begin{equation}
c^{\mathrm{IR,UV}}(m_{\mathrm{IR}})
=\frac{16}{3}\kappa_{\mathrm{IR}}\ln m_{\mathrm{IR}}-8.476(21)
=5.683(11)\ln m_{\mathrm{IR}}-8.476(21).
\label{eq:bugblatterIRFinite}
\end{equation}

\begin{table}[t]
\centering
\renewcommand{\arraystretch}{1.15}
\begin{tabular}{@{}cc cc cc cc@{}}
\toprule
$m_{\mathrm{UV}}$ & $m_{\mathrm{IR}}$ & $c^{\mathrm{UV}}$ & $-c^{\mathrm{IR,UV}}$
  & $c_{75}^{\mathrm{num}}$ & $c_{75}^{\mathrm{loc}}$
  & $c_{77}^{\mathrm{num}}$ & $c_{77}^{\mathrm{loc}}$ \\
\midrule
$1$ & $0.1$ & $76.529$ & $21.562(33)$ & $-21.38(11)$ & $76.71(11)$ & $3.97(13)$  & $102.06(13)$ \\
$1$ & $0.5$ & $76.529$ & $12.415(22)$ & $-12.18(22)$ & $76.77(22)$ & $13.14(21)$ & $102.08(21)$ \\
$5$ & $0.1$ & $46.122$ & $21.562(33)$ & $7.3(8)$     & $75.0(8)$   & $34.3(8)$   & $102.0(8)$   \\
$5$ & $0.5$ & $46.122$ & $12.415(22)$ & $17.5(9)$    & $76.1(9)$   & $43.9(7)$   & $102.5(7)$   \\
\bottomrule
\end{tabular}
\caption{Comparison of the finite contributions in Eq.~\eqref{eq:bugblatterLocFinite} across four auxiliary-mass pairs $(m_{\mathrm{UV}},m_{\mathrm{IR}})$ (with $\mu=1$). The production values quoted in Appendix~\ref{app:masterdecompositions} are taken from the highest-statistics point $(m_{\mathrm{UV}},m_{\mathrm{IR}})=(1,0.1)$.}
\label{tab:bugblatterMassCheck}
\end{table}

Table~\ref{tab:bugblatterMassCheck} demonstrates the cancellation of $m_{\mathrm{UV}}$ and $m_{\mathrm{IR}}$: although $c_{75}^{\mathrm{num}}$ and $c_{77}^{\mathrm{num}}$ vary by nearly $40$ units across the four points, the reconstructed values $c_j^{\mathrm{loc}}$ agree within statistical uncertainties (within $1\sigma$ everywhere except $2.2\sigma$ for $j=75$ at $(5,0.1)$ relative to $(1,0.1)$). In particular, isolating the $\ln m_{\mathrm{IR}}$ slope at $m_{\mathrm{UV}}=1$ via $[c_j^{\mathrm{num}}(1,0.5)-c_j^{\mathrm{num}}(1,0.1)]/(\tfrac{16}{3}\ln 5)$ yields $\kappa_{\mathrm{IR}}=1.072(29)$ for $j=75$ and $1.068(29)$ for $j=77$, consistent with $\kappa_{\mathrm{IR}}=1.0655(20)$ from Eq.~\eqref{eq:bugblatterIntegratedResult} and verifying the $1/\varepsilon$ pole of the four-momentum HTL representation in Eq.~\eqref{eq:bugblatterHTLCounterterm}.

Using the highest-statistics evaluation at $(m_{\mathrm{UV}},m_{\mathrm{IR}})=(1,0.1)$ gives the localized results quoted in Appendix~\ref{app:masterdecompositions}. Adding the contracted contributions of Eqs.~\eqref{eq:bugblatterContracted114} and \eqref{eq:bugblatterContracted116} according to Eq.~\eqref{eq:bugblatterSubtraction} then yields the master-integral expansions collected in Appendix~\ref{app:resultsmasters}.

\section{Cutting rules and \texorpdfstring{$\dot{\mathcal{I}}_{76}$}{I76}}
\label{app:cuttingrules}
Here we consider the integral
\begin{equation}
\begin{split}
\dot{\mathcal{I}}_{76}
=\int_{\{P_1P_2P_4\}P_3}&\frac{(P_2\cdot{P_3})^3}{P_1^2P_2^2P_3^2P_4^2(P_1-P_2)^2(P_1-P_4)^2(P_2-P_4)^2}\\
&\times\frac{1}{(P_2-P_3-P_4)^2(P_1-P_2+P_3)^2}
\end{split}
\end{equation}
using the cutting rules \cite{Ghisoiu:2016swa}. Starting from Eq.~\eqref{eq:momentafamily}, we have performed the changes of variables $P_1\rightarrow P_2-P_1$ and $P_4\rightarrow P_2-P_4$. In what follows, we use the shorthand for the integration measure associated with the cutting-rule method
\begin{equation}
\cint_{\pt} \equiv \left(\frac{e^{\gamma_\text{E}}\bar{\Lambda}^2}{4\pi}\right)^{\varepsilon} \int_\pt \frac{\theta(\mu-p)}{2p}, \qquad p \equiv \vert \pt \vert,
\end{equation}
keep the chemical potential $\mu$ explicit, and also abbreviate $A^{\mu}A^{\nu}A^{\sigma}=A^{\mu\nu\sigma}$. By cutting the different fermion propagators ($P_1,P_2,P_4$), we can express the integral as
\begin{align}
\dot{\mathcal{I}}_{76}=2\dot{\mathcal{I}}_{76}^{(12)}+\dot{\mathcal{I}}_{76}^{(14)}+\dot{\mathcal{I}}_{76}^{(124)},
\end{align}
where the superscript labels the cut fermion lines, the $(12)$ and $(24)$ cuts are equal by symmetry, and the zero- and one-cut contributions vanish as scaleless integrals.

We begin with the $(12)$ cut, which we write as
\begin{equation}
\begin{split}
\dot{\mathcal{I}}_{76}^{(12)}=\cint_{\mathbf{p}_1\mathbf{p}_2}\Bigg[&\frac{P_2^{\mu\nu\sigma}}{(P_1-P_2)^2}\int_{P_4}\frac{1}{P_4^2(P_4-P_1)^2(P_4-P_2)^2}\\
&\times\int_{P_3}\frac{P_3^{\mu\nu\sigma}}{P_3^2(P_3-P_2+P_4)^2(P_3-P_2+P_1)^2}\Bigg]_{\substack{P_{1,0}=ip_1\\P_{2,0}=ip_2}}.
\end{split}
\end{equation}
We may express the vacuum subintegral as a sum of two-dimensional Mellin--Barnes (MB) contour integrals using standard tools, see e.g. \cite{Tausk:1999vh,Dubovyk:2022obc,Smirnov:1999gc,Gluza:2007rt}. This produces
\begin{align}
\dot{\mathcal{I}}_{76}^{(12)}&=\left(\frac{e^{\gamma_\text{E}}{\bar{\Lambda}}^{2}}{4{\pi}}\right)^{2\varepsilon}\frac{1}{4(4\pi)^{2(2-\varepsilon)}}\cint_{\mathbf{p}_1\mathbf{p}_2}\bigg[(-2P_1\cdot{P_2})^{-2\varepsilon}\bigg]_{\substack{P_{1,0}=ip_1\\P_{2,0}=ip_2}}\times\sum_{j=1}^4\mathcal{I}^{\text{MB},(12)}_j,
\end{align}
where, up to a prefactor, each MB integral $\mathcal{I}^{\text{MB},(12)}_j$ has the form
\begin{align}
\mathcal{I}^{\text{MB},(12)}_j=\int_{-i\infty}^{+i\infty}\frac{\text{d}z_1}{2\pi i}\int_{-i\infty}^{+i\infty}\frac{\text{d}z_2}{2\pi i}\frac{\prod_i\Gamma(a_i+{b_i}z_1+{c_i}z_2)}{\prod_k\Gamma(a'_k+{b'_k}z_1+{c'_k}z_2)}.
\end{align}
Here $a_i, a'_k$ may depend on $\varepsilon$, $b_i,c_i,b'_k,c'_k$ are $\varepsilon$-independent real constants, and the contours separate left- and right-moving poles of the Gamma functions in the standard MB prescription. We perform the cut phase-space integral analytically, resolve the singularities in $\varepsilon$ using \texttt{MBresolve.m} \cite{Smirnov:2009up,Czakon:2005rk}, expand the resulting integrands in $\varepsilon$, and evaluate the MB integrals term by term. Rounding the numerical coefficients to six decimal places gives
\begin{equation}
\dot{\mathcal{I}}_{76}^{(12)}=\frac{\mu^4}{(4\pi)^8}\left(\frac{\bar{\Lambda}}{2\mu}\right)^{8\varepsilon}\Bigg(-\frac{1}{12\varepsilon^3}-\frac{0.888889}{\varepsilon^2}-\frac{5.360104}{\varepsilon}-25.608936\Bigg)+O(\varepsilon).
\end{equation}

Next we consider the $(14)$ cut, which reads
\begin{equation}
\begin{split}
\dot{\mathcal{I}}_{76}^{(14)}=\cint_{\mathbf{p}_1\mathbf{p}_4}\Bigg[&\frac{1}{(P_1-P_4)^2}\int_{P_2}\frac{P_2^{\mu\nu\sigma}}{P_2^2(P_2-P_1)^2(P_2-P_4)^2}\\
&\times\int_{P_3}\frac{P_3^{\mu\nu\sigma}}{P_3^2(P_3-P_2+P_4)^2(P_3-P_2+P_1)^2}\Bigg]_{\substack{P_{1,0}=ip_1\\P_{4,0}=ip_4}}.
\end{split}
\end{equation}
Here the MB representation reads
\begin{align}
\dot{\mathcal{I}}_{76}^{(14)}&=\left(\frac{e^{\gamma_\text{E}}{\bar{\Lambda}}^{2}}{4{\pi}}\right)^{2\varepsilon}\frac{1}{4(4\pi)^{2(2-\varepsilon)}}\cint_{\mathbf{p}_1\mathbf{p}_4}\bigg[(-2P_1\cdot{P_4})^{-2\varepsilon}\bigg]_{\substack{P_{1,0}=ip_1\\P_{4,0}=ip_4}}\times\sum_{j=1}^{72}\mathcal{I}^{\text{MB},(14)}_j,
\end{align}
where each $\mathcal{I}^{\text{MB},(14)}_j$ has the same form as for the $(12)$ cut. Using the same procedure as above, we find that the $1/\varepsilon^2$ coefficient vanishes within numerical precision, and obtain
\begin{equation}
\dot{\mathcal{I}}_{76}^{(14)} =\frac{\mu^4}{(4\pi)^8}\left(\frac{\bar{\Lambda}}{2\mu}\right)^{8\varepsilon}\Bigg(-\frac{0.131645}{\varepsilon}+0.580971\Bigg)+O(\varepsilon).
\end{equation}

Finally, cutting all three fermion propagators gives
\begin{equation}
\begin{split}
\dot{\mathcal{I}}_{76}^{(124)}=-\cint_{\mathbf{p}_1\mathbf{p}_2\mathbf{p}_4}\Bigg[&\frac{P_2^{\mu\nu\sigma}}{(P_1-P_2)^2(P_1-P_4)^2(P_2-P_4)^2}\\
&\times\int_{P_3}\frac{P_3^{\mu\nu\sigma}}{P_3^2(P_3-P_2+P_4)^2(P_3-P_2+P_1)^2}\Bigg]_{\substack{P_{1,0}=ip_1\\P_{2,0}=ip_2\\P_{4,0}=ip_4}}.
\end{split}
\end{equation}
We again write the vacuum subintegral in MB form, but now perform the three-particle phase-space integration prior to evaluating the MB integrals. This gives
\begin{align}
\dot{\mathcal{I}}_{76}^{(124)}=\frac{\mu^4}{(4\pi)^8}\left(\frac{\bar{\Lambda}}{2\mu}\right)^{8\varepsilon}\sum_{j=1}^{4}\mathcal{I}^{\text{MB},(124)}_j,
\end{align}
where each $\mathcal{I}^{\text{MB},(124)}_j$ has the same form as before. Following the same procedure yields
\begin{equation}
\dot{\mathcal{I}}_{76}^{(124)}=\frac{\mu^4}{(4\pi)^8}\left(\frac{\bar{\Lambda}}{2\mu}\right)^{8\varepsilon}\Bigg(\frac{1}{6\varepsilon^3}+\frac{1.777778}{\varepsilon^2}+\frac{10.851852}{\varepsilon}+51.803569\Bigg)+O(\varepsilon).
\end{equation}

Combining the unrounded results before rounding to six decimal places, we find
\begin{align}
\dot{\mathcal{I}}_{76}
&=\frac{\mu^4}{(4\pi)^8}\left(\frac{\bar{\Lambda}}{2\mu}\right)^{8\varepsilon}\big(1.166667+O(\varepsilon)\big).
\end{align}
While the $1/\varepsilon^3$ poles cancel analytically, the $1/\varepsilon^2$ and $1/\varepsilon$ poles cancel
numerically well beyond the displayed precision. The finite coefficient
is consistent with the dLTD result of $1.183(15)$ and agrees with $7/6$ to all displayed digits. The main source of numerical uncertainty is the evaluation of the two-dimensional
MB integrals.

We note that a similar approach can in principle be applied to other four-loop topologies, although the number of cuts and the complexity of the resulting phase-space and MB integrals depend strongly on the momentum signature.

\clearpage
\section{Contributions to \texorpdfstring{$c_0$}{c0} by color sector}
\label{app:c0sectors}
\enlargethispage{\baselineskip}

\begin{figure}[!htp]
    \centering
    \includegraphics[page=1,width=0.79\linewidth]{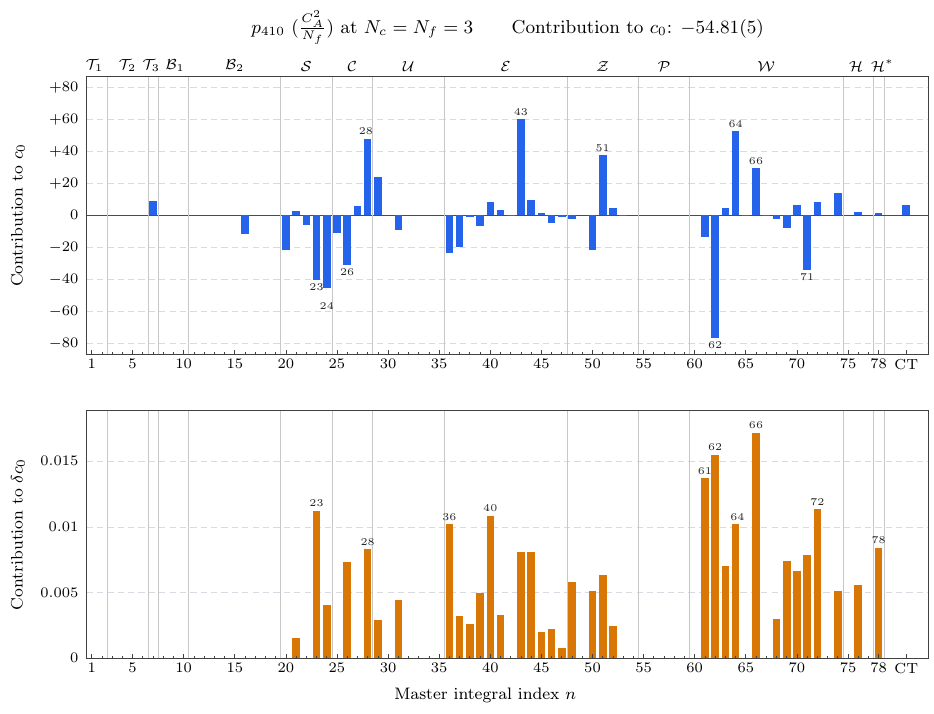}
    \par\medskip
    \includegraphics[page=2,width=0.79\linewidth]{figs/c0_contributions_by_sector.pdf}
    \caption{Master and counterterm contributions in the $p_{410}$ (top) and $p_{411}$ (bottom) sectors.}
    \label{fig:c0sectors410411}
\end{figure}

Figures~\ref{fig:c0sectors410411}--\ref{fig:c0sectors421430} show the contributions to $c_0$ separately for each color sector at $N_c=N_f=3$, including the corresponding color factor. As in Fig.~\ref{fig:c0_contributions}, the upper panel of each plot gives the finite contribution of each master, with the lower-loop coupling UV counterterms in the final bar (CT). The lower panel gives the standard error of each contribution.

\begin{figure}[!htp]
    \centering
    \includegraphics[page=3,width=0.91\linewidth]{figs/c0_contributions_by_sector.pdf}
    \par\medskip
    \includegraphics[page=4,width=0.91\linewidth]{figs/c0_contributions_by_sector.pdf}
    \caption{Master and counterterm contributions in the $p_{412}$ (top) and $p_{420}$ (bottom) sectors.}
    \label{fig:c0sectors412420}
\end{figure}

\begin{figure}[!htp]
    \centering
    \includegraphics[page=5,width=0.91\linewidth]{figs/c0_contributions_by_sector.pdf}
    \par\medskip
    \includegraphics[page=6,width=0.91\linewidth]{figs/c0_contributions_by_sector.pdf}
    \caption{Master and counterterm contributions in the $p_{421}$ (top) and $p_{430}$ (bottom) sectors.}
    \label{fig:c0sectors421430}
\end{figure}

\clearpage

\bibliographystyle{JHEP}
\bibliography{ref.bib}

\end{document}